\documentclass[journal=jctcce,manuscript=article]{achemso}

\usepackage{graphicx}% Include figure files
\usepackage{dcolumn}% Align table columns on decimal point
\usepackage{bm}% bold math
\usepackage[utf8]{inputenc}
\usepackage[T1]{fontenc}
\usepackage{amsmath}
\usepackage{mathptmx}
\usepackage{etoolbox}
\usepackage{multirow}
\usepackage[hidelinks]{hyperref}
\usepackage{subcaption}
\usepackage{booktabs}
\usepackage{orcidlink}

\makeatletter
\def\@email#1#2{%
 \endgroup
 \patchcmd{\titleblock@produce}
  {\frontmatter@RRAPformat}
  {\frontmatter@RRAPformat{\produce@RRAP{*#1\href{mailto:#2}{#2}}}\frontmatter@RRAPformat}
  {}{}
}%
\makeatother

\usepackage{comment} %to easily comment out large sections, in particular the benchmark data table versions

\author{Kenneth G. Dyall\orcidlink{0000-0002-5682-3132}} \affiliation{Dirac Solutions, Portland, OR 97229, U.S.A. Email: diracsolutions@gmail.com}
\author{Bruno Senjean\orcidlink{0000-0003-1706-015X}} \affiliation{ICGM, University of Montpellier, CNRS, ENSCM, Montpellier, France}
\author{Lucas Visscher\orcidlink{0000-0002-7748-6243}} \affiliation{Department of Chemistry and Pharmaceutical Sciences, Vrije Universiteit Amsterdam, De Boelelaan 1108, Amsterdam, 1081 HZ, Netherlands}
\email{l.visscher@vu.nl}

\title{Definition of correlating virtual orbitals for relativistic molecular calculations}

\begin{document}
\def\phm{\phantom{-}}
\def\ph{\phantom{0}}
\def\p#1{\mskip #1 mu}
\def\n#1{\mskip -#1 mu}
\def\ket#1{\vert\p2 #1\p2\rangle}
\def\bra#1{\langle\p2 #1\p2\vert}
\def\braopket#1#2#3{\bra{#1}\p2 #2 \p2\ket{#3}}
\def\braket#1#2{\langle\p2 #1 \p2\vert\p2 #2 \p2\rangle}
\def\proj#1{\vert\p2 #1\p2\rangle \langle\p2 #1\p2\vert}
\def\b#1{\hbox{\bf #1}}
\def\meh{m$E_{\rm h}$}
\newcommand{\luuk}[1]{\textcolor{orange}{#1}}
\newcommand{\ken}[1]{\textcolor{purple}{#1}}

\begin{abstract}
A method is proposed for reducing the size of the virtual space from an SCF calculation in a primitive basis set to a set of functions that correlate particular atomic shells. The reduction is done by projection onto the virtual space of a set of preselected primitives that contribute to the outermost maximum of the orbitals in an atomic shell, for each chosen shell of each atom in the molecule. The reduction produces a virtual space that is equivalent to the one resulting from contracted basis sets, but does not introduce any contraction errors in the orbital generation step of the calculation. The new scheme ensures a consistent set of virtuals across the potential energy surface of molecules, which is not guaranteed when using an energy cutoff to restrict the virtual space. Comparisons are made with calculations in contracted basis sets and to uncontracted calculations with an energy cutoff.
\end{abstract}
\maketitle
\newpage
\section{INTRODUCTION}
\label{intro}

In SCF calculations with uncontracted basis sets, there are many functions in the virtual space that are not useful when correlating the valence or outer core orbitals. These are usually of high energy, as they are composed of basis functions that represent the inner region of the orbitals, near the nuclei. As the correlation contributions are largest when the correlated occupied orbital and the correlating virtual functions cover the same region of space, some method for truncating the virtual space is needed, to remove virtuals that have little impact on the correlation energy of the outer orbitals.

The obvious way to avoid these extra virtuals is to run the SCF calculation in a contracted basis set. If a general contraction is used in which the basis set consists of the atomic HF orbitals augmented by some primitive functions for flexibility, the extra virtuals are automatically eliminated. This is the case for the correlation-consistent basis sets~\cite{cc1,cc2,cc3,cc4} in nonrelativistic calculations. However, if the basis set for the core is not single-zeta or if a segmented contraction is used for the core (as for example in the x2c-$N$ZVPall basis sets\cite{x2c-seg-2z3z,x2c-seg-4z}), the problem remains. Another issue, specific to relativistic calculations, is the significant difference in radial extent of p-type functions with different j quantum numbers\cite{Visscher.Dyall.1997}. Treating both the $p_{1/2}$ and $p_{3/2}$ functions with the same scalar basis set is possible by using uncontracted scalar basis sets as this provides the required flexibility to adjust the radial character under the influence of spin-orbit coupling. Finally, for 4-component relativistic calculations, running the SCF in an uncontracted basis is recommended due to the need to achieve the proper relation between the large and small components of the wave function; failure to do so can result in intruders from the negative-energy states into the positive energy spectrum, with catastrophic results~\cite{visscher1991, dyall_7p}. 

Given the use of uncontracted basis sets in relativistic calculations, one popular approach, used for instance in the DIRAC\cite{SaueStralen2020} and Chronus Quantum\cite{williamsyoung2020chronus-441} programs, is to truncate the resulting large virtual space using an energy cutoff to eliminate virtual orbitals with higher energies.  Ideally, the energy threshold (ethr) for the cutoff is chosen to include enough virtuals in the correlating space to ensure that the correlation of the chosen occupied orbitals is adequately represented. This approach can be justified by the fact that the spatial extent of atomic virtual orbitals decreases as the orbital energy increases (after an initial increase), and the correlation contribution is fairly spatially localized.

Selection of the correlating functions on the basis of a cutoff has its drawbacks. First, it does not guarantee that all the functions used for valence correlation of the isolated atoms with a given cutoff are used for correlation in the molecule. The eigenvalues of the Fock matrix are different when the molecule is formed, so the cutoff may select a different set of virtuals for correlation in the molecule than in the combined atom sets.

Second, as the geometry changes, the virtual orbital energies change, and virtuals may cross the energy cutoff, resulting in a change in the correlating space with geometry. For both of these reasons, the correlating space in the molecule is not strictly equivalent to the  correlating spaces of the isolated atoms or even of the molecule at different geometries. The consequences could be uneven behavior of properties evaluated across a potential energy surface, and inaccurate results where the atomic contributions are subtracted.

Third, the selection of the correlating space by use of a cutoff might not match the design of the atomic basis set that is used in the molecular calculations. Basis sets of the correlation-consistent type are usually designed to consist of the SCF orbitals as a generally contracted set, with the addition of a set of primitive functions that are chosen or optimized for electron correlation based on a specified active space of the SCF orbitals. If the cutoff is small enough to limit the correlating virtuals to those suitable for correlating the valence orbitals, it might not select the complete atomic correlating set; if it is made larger it might select more functions than needed, introducing functions more suitable for outer-core correlation.
\begin{figure}[!htbp]
    \centering
       \includegraphics[width=0.75\textwidth]{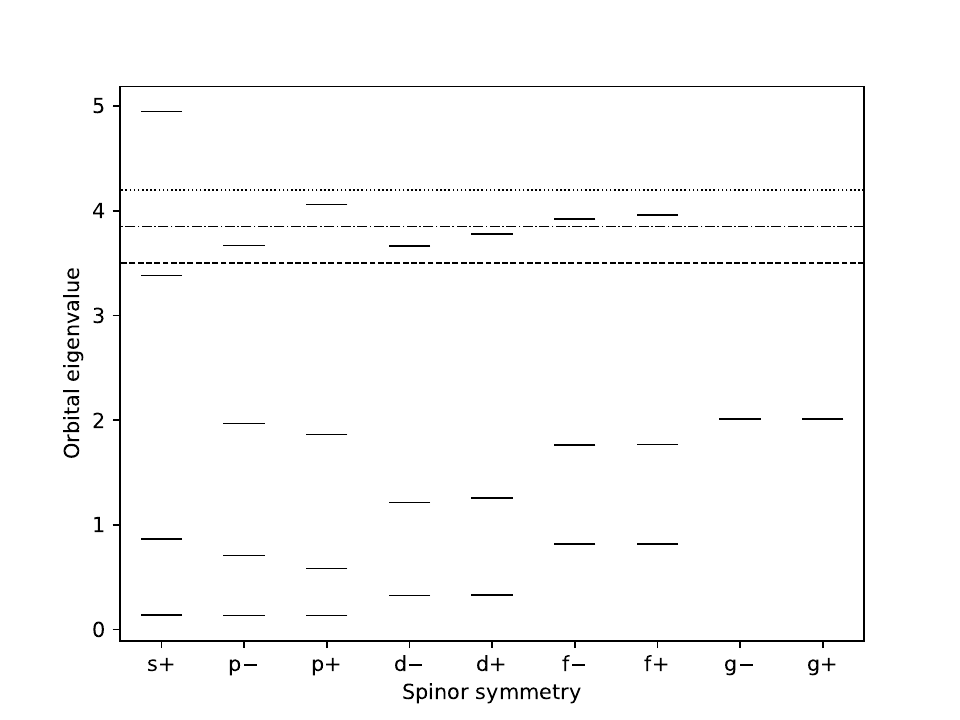}
    \caption{Virtual spinor energy levels in hartrees of Rn atom for the dyall.v4z basis set, showing cutoffs at 3.5, 3.85, and 4.2 hartrees.}
    \label{fig:Rncutoff}
\end{figure}
This point is illustrated in Fig.~\ref{fig:Rncutoff}, which shows the virtual orbital energies for neutral Rn in the Dyall v4z basis set~\cite{dyall_pqz}, sorted and ordered by symmetry. The three lines show different values of the cutoff, at 3.5, 3.85, and 4.2 hartrees. The correlating functions designed for this basis set comprise a 3s3p3d2f1g set. The lowest cutoff ensures that there are 3 s, 3 p, 2 f and 1 g function in the virtual set, but this cutoff excludes one of the d functions, such that the virtual set is 3s3p2d2f1g, with one less d function than the design. The second cutoff ensures that three d functions are included; however it also includes an extra function of p$_{1/2}$ symmetry but not of p$_{3/2}$ symmetry, making the set unbalanced for the two spin-orbit components. The third cutoff includes the extra p$_{3/2}$ function, but also includes an extra f function, so the basis set is now 3s4p3d3f1g, with one more p and one more f function than the design. None of these correspond to the designed basis set. This example illustrates the difficulties with the use of a cutoff even for atoms---and this is not an isolated case.

\begin{figure}[!htbp]
    \centering
       \includegraphics[width=0.7\textwidth]{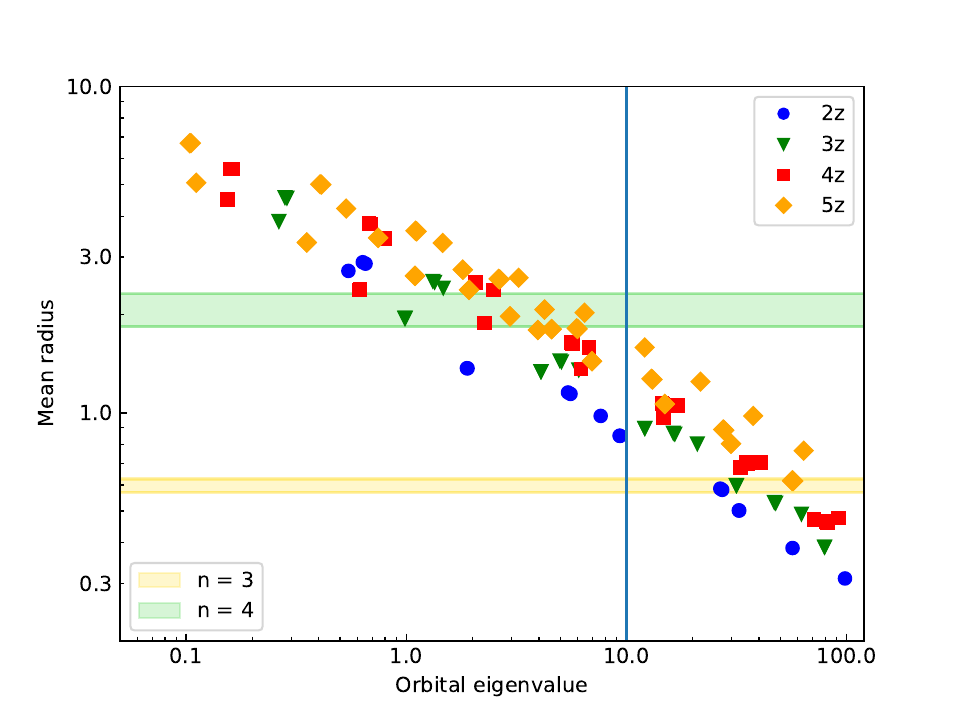}
    \caption{Virtual spinor mean radii in bohrs as a function of spinor energy in hartrees for Se with the 2z, 3z, 4z, and 5z Dyall v$N$z basis sets. Horizontal bands are the mean radius ranges for the $n=3$ and 4 shells.}
    \label{fig:Se_meanr}
\end{figure}

Fourth, the radial extent of the virtual orbitals for a given cutoff changes with the cardinality $N$ of the basis set (as in cc-pV$N$Z; $N$ is also called the zeta level). For a fixed cutoff, the virtuals for low $N$ contain a greater fraction of functions that are in the radial range for core correlation than for high $N$. Thus, the region of space that is correlated decreases in extent as the cardinality increases, for a fixed cutoff. This issue is illustrated in Fig.~\ref{fig:Se_meanr}, where the mean radius of the virtual spinors as a function of virtual spinor energy for the Dyall v$N$z basis sets ($N$=2,3,4,5) is shown for the Se atom. The horizontal bands show the mean radius range of the shells with the given principal quantum number $n$.
Using an energy threshold of 100 hartrees (a typical value) includes several virtuals with a mean radius in the range of the $n=3$ shell for the 2z, 3z, and 4z basis sets, but for the 5z basis set, the mean radius range hardly reaches the spatial extent of the outer maximum of the $n=3$ shell. To ensure the same spatial range is covered by the virtual set, the cutoff would in general need to be different for each cardinality. Here, an energy threshold of 10 hartrees (shown) ensures that the virtual spinors are not in the range of the $n=3$ shell, and there is a sizeable gap of a few hartrees between the eigenvalues for each cardinality. This is different from the Dirac default of 20 hartrees, where the gap is small, as well as the common 100 hartrees energy threshold already discussed.

Another proposed method for reduction of the virtual space is to recontract the basis set after the SCF calculation, using the contraction coefficients for the atomic basis sets \cite{li2026_recontraction}. This method proved to be inferior to the cutoff scheme, though large (>100 hartrees) energy thresholds had to be employed to achieve converged results in the latter scheme. This is also our experience with the use of a cutoff in the Dirac program, which was first introduced in 2001 by van Stralen and Visscher for the calculation of electric field gradients by relativistic coupled cluster methods\cite{StralenVisscher2002h7}. While the default energy threshold value for valence correlation is set to 20 hartrees, most Dirac users set it to at least 100 hartrees to get fully converged results, and still larger values when core electrons are also correlated. This yields large virtual spaces and a consequently large demand on computer resources.

In this paper, we propose a scheme that produces a molecular correlating virtual orbital set that is equivalent to the union of the constituent atom correlating sets. The basic idea is to start with the set of occupied molecular orbitals and unoccupied valence orbitals (the full optimized reaction space, FORS\cite{ruedenberg1982}), and add a set of primitive atomic basis functions for each atom that are designed for correlation of particular atomic shells. The primitive functions are assumed to be already in the atomic basis sets used for the molecule. 
This method of construction of the molecular correlating space is a molecular equivalent of the correlation-consistent approach of Dunning et al.~\cite{cc1} for constructing atomic basis sets, where Gaussian primitives are added to the atomic Hartree-Fock occupied orbitals. In other words, it provides the benefit of using a contracted basis set, but without the contraction error, in a molecular calculation.

These primitive virtual functions must be converted into molecular orbitals. The simplest approach is to orthogonalize them to the occupied orbitals. However, this is problematic for 4-component calculations because mixing with negative energy solutions is to be avoided and the proper relation between the large and the small components of the virtual orbitals is to be established. For correlating methods that involve perturbation theory, it is furthermore convenient to define correlating functions as eigenfunctions of the molecular Fock matrix. 

The paper is structured as follows. In the Theory section we first present a method to project the correlating primitives onto the virtual space that produces correlating virtuals as eigenfunctions of the molecular Fock matrix. In the Methodology section we discuss how designated correlating functions were defined for the basis sets that were used in this work. For the basis sets used in the relativistic calculations we report also a reoptimization of the original Dyall basis sets such that the number of exponents representing each antinode of the occupied orbitals is guaranteed to have $N$ exponents for an $N$z basis set. In the Results section we show results obtained with this new scheme for nonrelativistic and relativistic (X2C as well as full 4C) calculations. These results are discussed in a Discussion session. In the final Conclusions and Outlook section we consider further refinement of the current scheme to describe core correlation and its possible use in local correlation approaches.

\section{THEORY}
\label{theory}

We define two different sets of functions and corresponding Hilbert spaces, a molecular space $M$ spanned by the molecular basis set, consisting of functions $\chi_\mu^M$, and a space $C$ spanned by the correlating primitive basis set, consisting of functions $\chi_\kappa^C$. Both sets of defining functions are normalized, but not necessarily orthogonal. The space $C$ will usually be a subspace of the space $M$, but this is not strictly necessary as we will demonstrate by an example in the Results section. 

We use Greek indices for primitive basis functions and Roman indices for linear combinations such as molecular orbitals and projected functions. When expansion coefficients are written in uppercase, they refer to normalized linear combinations, while lowercase coefficients refer to unnormalized linear combinations. We use the convention that repeated indices are summed over, unless otherwise stated.

We start by dividing space $M$ into two spaces, labeled $A$ for active, and $V$ for virtual. The smallest possible choice for the active space would be the set of occupied molecular orbitals, but it is preferable to choose a slightly larger space which also encompasses the valence virtual orbitals that form the antibonding counterparts of the bonding molecular orbitals. In this work we utilize intrinsic atomic orbitals (IAOs) as obtained by the implementation described in reference \citenum{senjean2021generalization-408}. The size of this active space is then identical to the size obtained by employing a minimal basis set, with the IAO procedure guaranteeing that the occupied space is spanned exactly. The virtual space is the complement of this active space: $V = M \ominus  A$.
With this separation we can define projected correlating functions as
\begin{equation}\label{projcorr-raw}
  \ket{\phi_k^P} = \proj{\phi_a^{V}} \chi_\kappa^C\rangle =  \ket{\phi_a^V} c^{VP}_{a \kappa}
\end{equation}
This projection serves to remove parts of the correlating functions already contained in space $A$ or lying outside space $M$. The procedure is similar to a variant of the projected atomic orbital scheme\cite{PULAY1983151} that was recently proposed for use in projection-based embedding\cite{szirmai2024projected-27a}, but has implementation differences in the steps following the projection. In the scheme presented here, the resulting functions are renormalized via symmetric orthonormalization 
\begin{equation}
\label{eq:symorth}
\mathbf{C}
=
\mathbf{c}
\left(
\mathbf{c}^{\dagger}\mathbf{c}
\right)^{-1/2}
\end{equation}
to obtain the set
\begin{equation}\label{projcorr}
  \ket{\phi_k^{C}} =  \ket{\phi_a^V} C^{VC}_{a k}
\end{equation}
The functions $\phi_k^{C}$ resemble the originally designed correlating functions and are orthonormal among themselves as well as with respect to the functions that comprise the active space. 

The correlating set thus generated is suitable for dynamic correlation. To construct the full correlating set, the valence virtuals are added to this set for the nondynamical correlation. With either only the correlating set (cor) or the combined set (vcor), we  compute the Fock matrix as
 \begin{equation}
    \mathbf{F}^{CC} =  \mathbf{C}^{VC\dagger} \mathbf{F}^{VV} \mathbf{C}^{VC}.
\end{equation}
Diagonalizing this matrix yields a set of canonical virtuals that can be used without further modification in correlation calculations.

The method described above works well for orbitals defined in terms of scalar functions (as in nonrelativistic methods) or in 2-spinor functions (as in the X2C\cite{jensen:rehe2005,KutzelniggLiu200587e} approach). For orbitals defined in terms of 4-spinor functions, an additional step is needed because the correlating functions are defined only in terms of their large component part. Simple projection would thereby introduce a picture change error. We solve this complication by first defining an exact Foldy-Wouthuysen (FW) transformation. This transformation can be used to transform the positive-energy 4-spinors to a set of 2-spinors that have a 1:1 correspondence to the original molecular 4-spinors. Defining the positive-energy spinor coefficients as 
\begin{equation}
    \b{C}^+ = \left ( \begin{array}{c}
      \b{C}^{L+}\\
      \b{C}^{S+} 
    \end{array}\right )
\end{equation}
where $\b{C}^{L+}$ are the large-component 2-spinors and $\b{C}^{S+}$ are the small-component 2-spinors for the positive-energy states, the positive-energy FW-transformed two-spinor coefficients can be written as
\begin{equation}
    \b{C}^{FW+} = (\b{S}^{LL})^{-1/2}\left({\b{S}^{LL}+\b{X}^\dagger\b{S}^{SS}\b{X}}\right)^{1/2} \b{C}^{L+}
\end{equation}
where
\begin{equation}
    \b{X}\b{C}^{L+} = \b{C}^{S+}
\end{equation}
and $\b{S}^{LL}$ and $\b{S}^{SS}$ are the large and small component overlap matrices in the 2-spinor basis. The premultiplication by $ (\b{S}^{LL})^{-1/2}$ is done for convenience, allowing subsequent operations to work in a nonorthogonal basis with the $\b{S}^{LL}$ metric.

With the virtual spinors transformed to FW form, the primitive correlating functions can then be projected onto the virtual spinors, and the $\mathbf{c}^{VP}$ and $\mathbf{C}^{VC}$ matrices can be determined as described above. The resulting transformation of the virtual spinor set in the FW basis can be applied directly to the 4-component MO coefficients, due to the 1:1 correspondence between the FW 2-spinors and the Dirac 4-spinors. Thus, the $C^{VC}_{a k}$ coefficients should be understood to refer to either two- or four-component virtual MOs. 

\section{METHODOLOGY}
\label{Methodology}

The approach described above has been applied with two basis set types: the correlation-consistent sets\cite{cc1,cc2,cc3,cc4} and the Dyall sets, restricted to  the s and p blocks up to the 5s and 5p shells\cite{dyall_pdz,dyall_ptz,dyall_pqz,dyall_s,dyall_core_corr,dyall_light,dyall_s_5z,dyall_p_5z}, and reoptimized as described below. The Dyall sets were always used in uncontracted form, the correlation-consistent basis sets were used in both contracted and uncontracted form in the molecular SCF calculations.

Molecular calculations were performed with a developer version of the DIRAC program\cite{SaueStralen2020} which features an integrated version of orbital manipulation code ROSE\cite{senjean2021generalization-408} in which the projection scheme is implemented. ROSE was furthermore employed as a stand-alone program using its Psi4\cite{SmithSherrill2020} interface to obtain nonrelativistic results.  

\subsection{Reoptimization of the Dyall Basis Sets}

In order to ensure that the correlation-consistent paradigm of $N-1$ correlating primitives for a shell in an $N$-zeta basis set was maintained, it was necessary to reoptimize several of the Dyall basis sets, so that each antinode in each atom has at least $N$ primitives. This reoptimization is part of a larger project to ensure consistency of basis set structure and optimization approaches across the periodic table. 

Briefly, an additional s function was added to the 4z basis sets for the 3p, 4s, 4p, 5s, and 5p elements, and an extra p function for the 5p elements. The basis sets for the group 2 elements were updated to include a representation of the $(n-1)$d orbital. As well, some reoptimization of the SCF sets and correlating sets were performed to either correct errors or improve quality. Basis set reoptimizations were performed with the same methods as for the original basis sets,~\cite{dyall_pdz,dyall_ptz,DyFaeBas,Sethetal,DyallCCC} using the basis set extensions of the General Relativistic Atomic Structure Package GRASP~\cite{DyFaeBas} and the RAMCI program~\cite{Sethetal} for the reoptimizations of the SCF and correlating sets respectively.

The method for generation of diffuse functions was also changed. Diffuse functions were determined for the highest shell in each atom by extending the exponent set in an even-tempered sequence from the smallest two exponents. This procedure was applied to both SCF and correlating exponents. Where there was only one correlating exponent for a given symmetry, the even-tempered ratio was taken from the next lowest symmetry. The use of even-tempered extension avoids the problem of optimizing diffuse functions where the atom has a small or no electron affinity. On the other hand, the exponents are often larger than those optimized on the anion, particularly for low angular momenta. 

Polarization functions for the outer core were determined by taking the geometric mean of the largest exponent for the valence shell (principal quantum number $n$) and the smallest exponent for the sub-valence shell (principal quantum number $n-1$). As for the diffuse functions, the procedure was applied to both SCF and correlating exponents; if the sub-valence shell functions had higher angular momenta than the valence shell, the ratio of the sub-valence exponent to the geometric mean for the highest angular momentum in the valence shell was used for the higher angular momenta in the sub-valence shell. The functions are only added to the basis set if they do not create a linear dependence problem (i.e. if the ratio to the nearest exponents is smaller than about 1.4).

\subsection{Determination of Correlating Virtuals}

For the correlation-consistent sets\cite{cc1,cc2,cc3,cc4} we took the basis sets as tabulated in the Dirac program\cite{SaueStralen2020} and identified, with the aid of a script, the primitives used in uncontracted form in the cc-pV$N$Z basis set (with $N$ the cardinal number or zeta level) as the correlating virtuals. Additional correlating virtuals for core-valence correlation were identified from the difference between the cc-pCV$N$Z and the corresponding cc-pV$N$Z set. The exponents used for augmentation were similarly identified from the differences between the aug-cc-pV$N$Z and cc-pV$N$Z sets.\newline

For the Dyall basis sets, correlating primitives for projection were defined shell by shell for each element and zeta level by selection from the primitives for the shell.
These primitives were taken from three sources:
\begin{itemize}
    \item Primitives from each occupied orbital in the shell, which provide radial correlation for those orbitals and some angular correlation. These primitives are the ones that contribute to the outermost antinode of the orbital: that is, they are the primitives that have coefficients for the outermost antinode of the orbital that are of appreciable magnitude and the same sign.
    \item Primitives for angular momenta higher than in the shell but still in the range of occupied orbital angular momenta. These primitives are chosen to span the same radial range as the correlating primitives for the occupied orbitals of the shell, described in the previous item. For example, for the $n=2$ shell of Kr, these would be primitives taken from the d orbital set that have the same radial range as the primitives chosen for the 2p orbital. The range is defined in terms of the RMS radius of the primitive Gaussian.
    \item Primitives that were optimized for correlation of the shell and are of higher angular momenta than the occupied orbitals.
\end{itemize}
These primitives will be called the "source" primitives for the method of determination of the correlating virtual set. The number of source primitives for each occupied atomic orbital in a shell is equal to or greater than the zeta level, $N$. For higher angular momenta, the number of source primitives decreases by one for each unit of angular momentum, in both the correlation-consistent sets and the Dyall sets. 

The source primitive sets were permitted to have members in common for adjacent shells, provided that each shell has at least $N$ members. Sharing of correlating primitives between adjacent shells results in a reduction of the total number of virtual spinors generated, due to elimination of redundant exponents. The redundant exponents are eliminated when combining exponent sets for the adjacent shells. 

From the source primitives for a shell, $N-1$ primitives were selected for each occupied angular momentum and projected onto the atomic virtual space (which does not contain the valence virtuals due to the use of symmetry). All primitives were selected from the source set for the higher angular momenta. These primitives were canonicalized for use in atomic multireference singles and doubles configuration interaction (MR-SDCI) calculations. Excitations were taken out of all orbitals in the shell into the canonicalized selection of primitives from the source set. The selection was varied to determine the one that gave the lowest energy; this selection of primitives was designated as the correlating primitive set for the shell.  With this approach, the correlating primitive set follows the correlation-consistent prescription, and hence the projected virtuals in a molecular calculation also follow this paradigm.

Diffuse functions added for a description of the anion were  added to the final primitive set for the outer shell, because they are needed for correlation of the anion. Outer core polarization functions for the s block, and functions used to describe the dipole polarization of the ($n-1$)d orbitals in the lower p block were also included in the final primitive set, as they are useful for core-valence correlation.

\subsection{Final basis set definitions}

New basis sets have been defined for the atoms of the s and p blocks based on the reoptimizations described above. For a given SCF basis set and cardinality $N$, a basis set was defined for each principal quantum number $n$ that includes  correlating functions for the $n$ shell and all higher shells. The shells are labeled by a "level" value rather than the principal quantum number, because it is common to select shells for correlation starting from the outermost. The shell with the highest principal quantum number is designated as level 0, and shells are labeled with increasingly large negative integers as $n$ decreases: thus we can write the level value $L$ for a shell designated by the principal quantum number $n$ as
\begin{equation}
    L = n - n_{max}
\end{equation}
The basis sets are labeled as dyall.$N$z$L$, where $N$ is the cardinality and $L$ is the level, for example dyall.4z-2 where $N=4$ and $L=-2$. This notation seeks to preserve the concept embodied in the v$N$z and cv$N$z designations of basis sets, but also make it easier to select a basis set according to the shells that are to be correlated. As an example, for Xe, the basis set for level $-2$ includes the correlating functions for the valence $n=5$ shell (5s and 5p), the outer core $n=4$ shell (4s, 4p, and 4d) and the next shell, $n=3$ (3s, 3p, and 3d).  

Basis sets with one level of augmenting diffuse functions were also defined, and are labeled as dyall.a$N$z$L$. The outer core polarization functions were included in the basis set for level $-1$ and all lower levels.

Sets of correlating primitives for each shell of each atom of the s and p blocks up to $n=5$ have been determined for the corresponding reoptimized Dyall 2z, 3z, 4z, and 5z basis sets. The sets were selected on the basis of MR-SDCI calculations for the shell under consideration. The correlating primitive sets are defined for each individual shell, and are labeled with the level for that shell. The supplied files list the exponents of the correlating primitives for each level.

The reoptimized basis sets and correlating primitives in the formats required by the Dirac and ROSE codes are included in a data repository placed on Zenodo. The definition of valence virtual functions by ROSE requires orbital coefficients from atomic reference calculations with the same basis and Hamiltonian as used in the molecule. These data files are also included in this data repository.

\subsection{Basis set extrapolation}
For the correlation consistent and Dyall basis sets, which yield smooth convergence with the cardinal number of the set it is possible to employ basis set extrapolation techniques. Here we used the standard split of the correlation-consistent basis-set limit into two parts: at each internuclear distance the SCF energy is extrapolated with the three-point exponential form $E_\mathrm{SCF}(N)=E_\mathrm{SCF}^\infty+A\,e^{-BN}$ through the DZ, TZ and QZ values ($N=2,3,4$)~\cite{Feller1993}, while the correlation energy $E_\mathrm{corr}=E_\mathrm{CCSD(T)}-E_\mathrm{SCF}$ is extrapolated with the two-point $N^{-3}$ form, $E_\mathrm{corr}^\infty=(4^3E_\mathrm{corr}^{\mathrm{QZ}}-3^3E_\mathrm{corr}^{\mathrm{TZ}})/(4^3-3^3)$, from the TZ and QZ values only~\cite{Helgaker1997,Halkier1998}. 

\subsection{Determination of spectroscopic constants}
For the diatomic molecules in the relativistic calculations we computed the energy at eleven equally spaced bond distances with a spacing of 0.02~\AA{} (a total range of 0.2~\AA{}) for each basis set, using the same grid for all methods (except for the F$_2$ DZ aug ethr curve where 10 points were used). For CO, CS and CSe the grid is the same for all basis sets, while for CTe and the halogens it was shifted between basis sets (by up to about 0.1~\AA) such that the equilibrium distance lies near the middle of the grid, between 36\% and 70\% of its range in all cases. This allows an accurate fit with a sixth-degree polynomial in the displacement from the mean distance of the grid, determined by least squares through all points. The equilibrium bond length $R_e$ is the position of the minimum of this polynomial, and the harmonic force constant $k$ is its second derivative at that minimum, $k=\mathrm{d}^2E/\mathrm{d}R^2|_{R_e}$. The harmonic frequency follows as $\omega_e=\frac{1}{2\pi c}\sqrt{k/\mu}$, with $\mu$ the reduced mass of the most abundant isotopologue ($^{12}$C$^{16}$O, $^{12}$C$^{32}$S, $^{12}$C$^{80}$Se, $^{12}$C$^{130}$Te, $^{19}$F$_2$, $^{35}$Cl$_2$, $^{79}$Br$_2$, $^{127}$I$_2$). 

For the nonrelativistic Psi4 calculations the grids depend on the basis set: for the DZ basis sets (cc-pVDZ, cc-pCVDZ) we used 17 points with a spacing of 0.005~\AA{} (range 0.08~\AA), and for the TZ and QZ basis sets 13 points with a spacing of 0.002~\AA{} (range 0.024~\AA), centred on the minimum. For LiF and Cl$_2$ with the cc-pCV basis sets the grids were first extended to bracket the minimum, and the 13 points around the minimum were used. For CS and CSe we used the 11-point grid with 0.02~\AA{} spacing of the relativistic calculations (8 points for CSe in the cc-pVQZ basis). The energy at the minimum, $R_e$ and $\omega_e$ were obtained from a sixth-degree polynomial for the 17- and 11-point grids and from a fourth-degree polynomial for the 13- and 8-point grids, in the way described above.

With these grids, the fit uncertainties were found to be below 0.01 pm for R$_e$ and below 0.1 cm$^{-1}$ for $\omega_e$, except for the F$_2$ QZ and aug-QZ ethr curves (0.6 and 0.3 cm$^{-1}$) and the nonrelativistic CSe cc-pVQZ and N2 cc-pCVTZ fits (0.13 and 0.16 cm$^{-1}$). These uncertainties are small compared to the differences between truncation methods that we consider in this work.

\section{Results}

In the current work we focus on use of the method as a relativistic variant of the correlation-consistent approach that utilizes correlating primitives in conjunction with contracted occupied orbitals to create an economical description of electron correlation effects. We therefore considered a number of sample applications that illustrate the utility of our new method, highlight the importance of the valence virtuals and allow for comparisons with calculations that use contraction or virtual cutoffs.

\subsection{Nonrelativistic results}
For the first validation of our approach we consider diatomic molecules and compute potential energy curves using the CCSD(T) method. We considered 4 types of calculations with corresponding abbreviations indicated in parentheses: 
\begin{enumerate}
    \item cc-pV$N$Z basis sets in the conventional contracted form (con)
    \item cc-pV$N$Z basis sets in uncontracted form (unc)
    \item an uncontracted SCF calculation with only the projected correlating functions in the correlating space (cor)
    \item an uncontracted SCF calculation with valence virtual orbitals as well as projected virtuals in the correlating space (vcor)
\end{enumerate}
All virtual orbitals generated by the method are used for correlation.
The con and vcor methods give an identical number of virtual orbitals but differ in the description of the occupied orbitals. In the vcor method these are expressed in the flexible uncontracted basis, while in the con method the reduction of the orbital basis relative to uncontracted also affects the SCF stage and therefore the generated occupied orbitals. The fully uncontracted approach (unc) will be considered as the reference for the other approaches, and results are given in terms of deviations with respect to this reference.

\begin{figure}[htbp] 
\centering 
\includegraphics[width=0.44\textwidth]{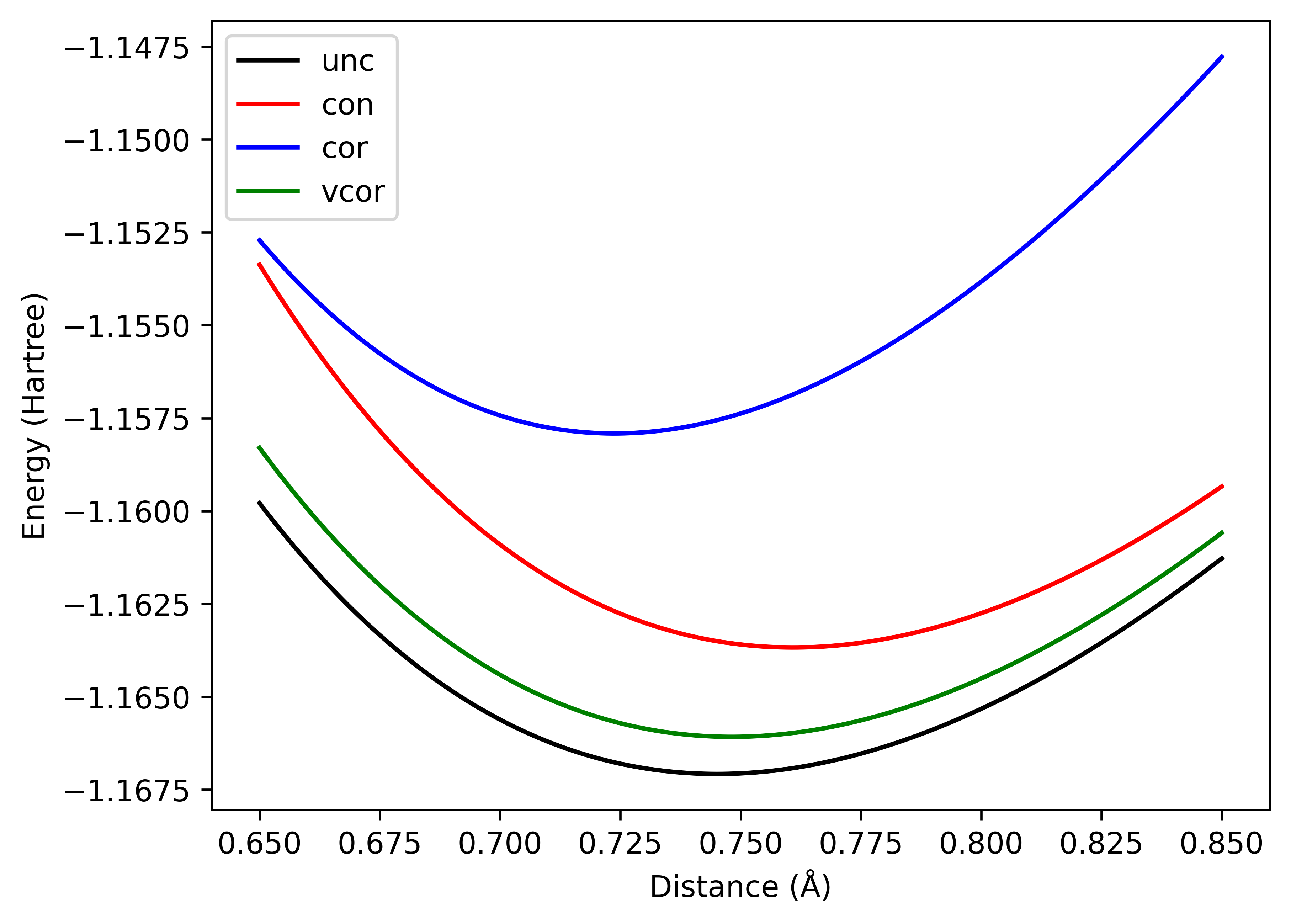}%
\hfill
\includegraphics[width=0.44\textwidth]{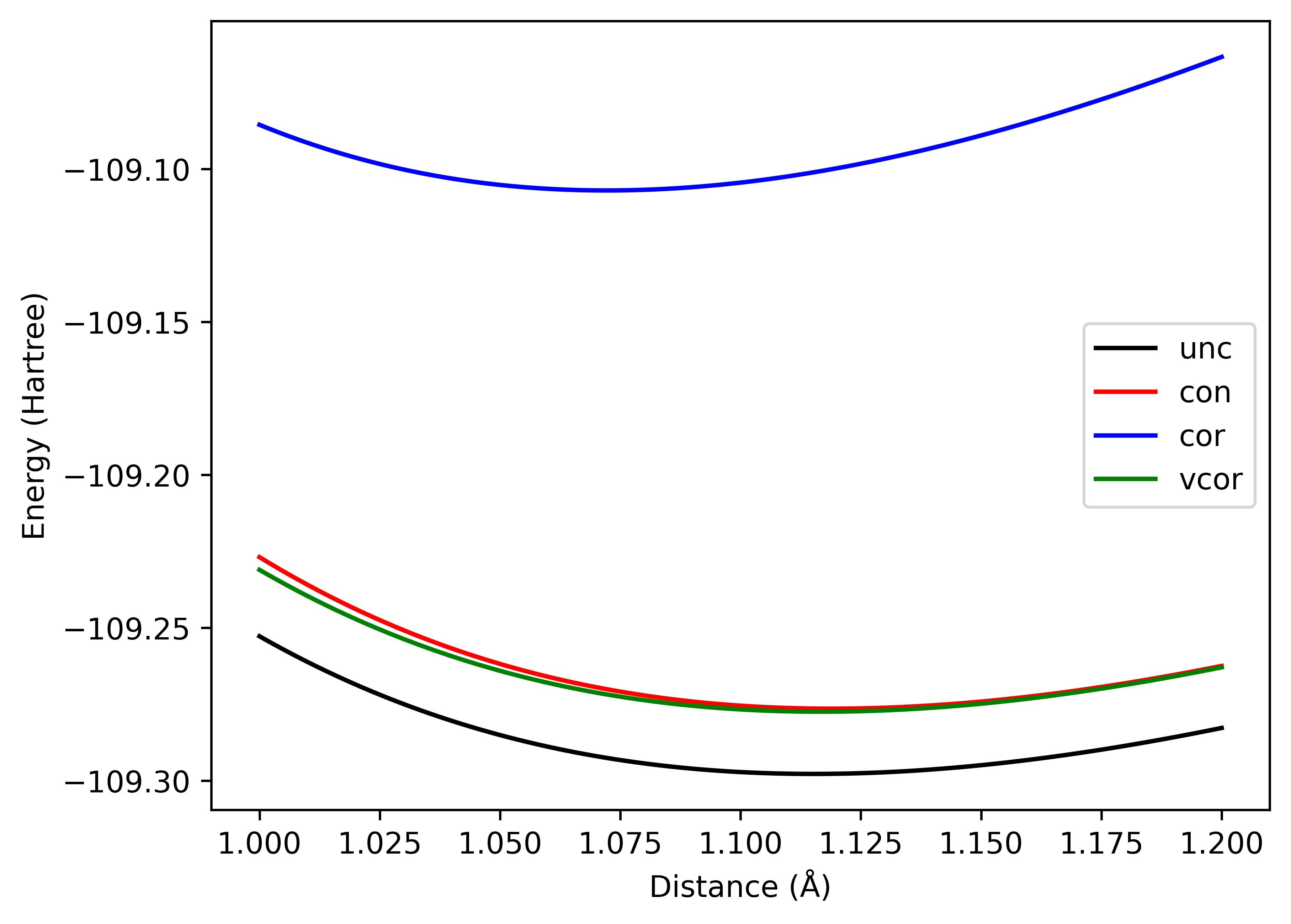}%
\hfill
\caption{Potential energy curves for nonrelativistic CCSD(T) calculations with the cc-pVDZ basis. Left: H$_2$, Right: N$_2$.} 
\label{fig:cor_failure}
\end{figure}

As shown in Figure~\ref{fig:cor_failure} for the hydrogen and nitrogen molecules, the effects of the orbital space reduction are substantial for the small cc-pVDZ basis. The con and vcor approaches give nearly identical results with the vcor approach giving a slightly smaller parallellity error and thereby also a smaller deviation in the equilibrium bond length relative to the unc reference (Table \ref{tab::nonrel_results}). The cor approach performs clearly worse, with a larger and also more distance-dependent  energy deviation. This indicates that adding only the correlating functions (relying on them to capture the valence virtuals) is insufficient. Analysis of the orbital energies of the recanonicalized virtuals of N$_2$ shows an upward shift of the $\pi^*$ orbitals by 0.22 Hartree relative to the uncontracted result and thereby a first indication of the cause of this underestimation of the correlation energy. A more detailed analysis of the large error of the cor approach was carried out for the restricted MP2 correlation energy of the H$_2$ molecule. For real spatial orbitals this energy is given by:
\begin{equation}
    E^{MP2}=-\sum_{ab}\frac{(\sigma_g a|\sigma_g b)^2}{\epsilon_a+\epsilon_b-2\epsilon_{\sigma_g}}
\end{equation}
where $(pq|rs)$ are two-electron Coulomb repulsion integrals in Mulliken notation, and $\epsilon_p$ is the orbital energy of a spatial orbital $\phi_p$ (p = a, b for the virtual orbitals). The energy of the only doubly occupied orbital, the bonding $\sigma_g$ orbital, is unchanged by our procedure. The virtual orbital energies are shifted upwards as observed in the $N_2$ case. Analysis of the integrals revealed furthermore that the size of the numerator in this expression is underestimated when only the correlating primitives are used to define the virtual space. The combined effects of the too large denominators and the too small numerators lead to the significant underestimate of the correlation energy visible in Figure~\ref{fig:cor_failure}. One may interpret both effects as caused by  missing the antisymmetric combination of core tails in the cor virtual space. This part of the uncontracted valence space cannot be recovered by the rather diffuse valence correlation functions that comprise the cor space. We also considered the cor approach for the other molecules listed in Table~\ref{tab::nonrel_results} and found
 similar results. The simple cor approach is thereby invalidated as a suitable alternative to conventional contraction. 

\begin{table*}[t]
\centering
\small
\caption{\label{tab::nonrel_results} Total energy $E$ ($E_{\textrm h}$), equilibrium bond length $R_e$ (pm) and harmonic frequency $\omega_e$ (cm$^{-1}$) of the uncontracted (unc) nonrelativistic CCSD(T) calculations, and the errors $\Delta E$ (m$E_h$), $\Delta R_e$ (pm) and $\Delta\omega_e$ (cm$^{-1}$) relative to them of the contracted basis (con) and valence-correlation projection (vcor) calculations. 
MAD: mean absolute deviation over the molecules of each basis set of $\Delta E$ (m$E_\textrm{h}$), $\Delta R_e$ (pm) and $\Delta\omega_e/\omega_e$(unc) (in percent). 
$N_\mathrm{virt}$: number of virtual orbitals: total (unc) / reduced (con and vcor, which have the same number).}
\resizebox{\textwidth}{!}{%
\begin{tabular}{llrrrcrrrrrr}
\toprule
 & & \multicolumn{3}{c}{unc} & & \multicolumn{2}{c}{$\Delta E$} & \multicolumn{2}{c}{$\Delta R_e$} & \multicolumn{2}{c}{$\Delta\omega_e$}\\
\cmidrule(lr){3-5}\cmidrule(lr){7-8}\cmidrule(lr){9-10}\cmidrule(lr){11-12}
Molecule & Basis & $E$ & $R_e$ & $\omega_e$ & $N_\mathrm{virt}$ & con & vcor & con & vcor & con\phantom{0\%} & vcor\phantom{0\%}\\
\midrule
H$_2$ & cc-pVDZ & $-1.16708$ & 74.51 & 4373.2 & 13 / 9 & 3.40 & 1.00 & 1.58 & 0.31 & 9.3\phantom{0\%} & $-8.9$\phantom{0\%} \\
HF &  & $-100.25224$ & 91.28 & 4202.2 & 28 / 14 & 24.09 & 21.75 & 0.70 & 0.14 & $-52.1$\phantom{0\%} & $-14.3$\phantom{0\%} \\
LiF &  & $-107.18428$ & 156.43 & 960.1 & 46 / 22 & 28.59 & 24.24 & 2.74 & 0.98 & 10.2\phantom{0\%} & $-4.4$\phantom{0\%} \\
N$_2$ &  & $-109.29782$ & 111.51 & 2323.5 & 45 / 21 & 21.34 & 20.07 & 0.38 & 0.16 & 15.4\phantom{0\%} & $-1.0$\phantom{0\%} \\
F$_2$ &  & $-199.14132$ & 144.43 & 781.9 & 43 / 19 & 42.92 & 42.17 & 1.33 & 0.62 & 1.9\phantom{0\%} & $-6.0$\phantom{0\%} \\
Cl$_2$ &  & $-919.28080$ & 204.71 & 522.2 & 65 / 19 & 16.43 & 14.94 & 0.73 & 0.40 & $-15.2$\phantom{0\%} & $-3.9$\phantom{0\%} \\
CO &  & $-113.07866$ & 113.84 & 2135.0 & 45 / 21 & 23.68 & 21.80 & 0.62 & 0.19 & 8.9\phantom{0\%} & $-0.3$\phantom{0\%} \\
CS &  & $-435.61701$ & 156.42 & 1262.3 & 56 / 21 & 11.69 & 11.29 & 0.29 & 0.24 & $-1.3$\phantom{0\%} & $-3.1$\phantom{0\%} \\
CSe &  & $-2437.86847$ & 170.02 & 1023.6 & 83 / 21 & 17.37 & 13.98 & 0.62 & 0.44 & $-6.7$\phantom{0\%} & $-5.6$\phantom{0\%} \\
\midrule
MAD &  &  &  &  &  & 21.06 & 19.03 & 1.00 & 0.39 & 0.84\% & 0.38\% \\
\midrule
H$_2$ & cc-pVTZ & $-1.17268$ & 74.25 & 4410.3 & 31 / 27 & 0.35 & 0.30 & 0.01 & $-0.01$ & $-0.9$\phantom{0\%} & $-2.7$\phantom{0\%} \\
HF &  & $-100.34416$ & 91.70 & 4175.9 & 53 / 39 & 5.80 & 5.72 & 0.03 & 0.03 & 1.5\phantom{0\%} & 0.7\phantom{0\%} \\
LiF &  & $-107.27121$ & 157.57 & 911.6 & 79 / 54 & 7.60 & 6.39 & 1.19 & 0.33 & $-11.0$\phantom{0\%} & $-6.6$\phantom{0\%} \\
N$_2$ &  & $-109.38029$ & 110.23 & 2350.1 & 77 / 53 & 6.35 & 5.79 & 0.14 & 0.05 & $-4.2$\phantom{0\%} & $-4.4$\phantom{0\%} \\
F$_2$ &  & $-199.30798$ & 141.48 & 923.9 & 75 / 51 & 11.87 & 11.70 & 0.10 & $-0.01$ & $-3.9$\phantom{0\%} & $-1.6$\phantom{0\%} \\
Cl$_2$ &  & $-919.43102$ & 201.69 & 546.5 & 101 / 51 & 4.39 & 4.17 & 0.09 & 0.03 & $-0.8$\phantom{0\%} & 0.2\phantom{0\%} \\
CO &  & $-113.16213$ & 113.45 & 2156.2 & 77 / 53 & 6.55 & 5.94 & 0.13 & 0.03 & $-2.4$\phantom{0\%} & $-1.0$\phantom{0\%} \\
CS &  & $-435.69627$ & 154.88 & 1270.9 & 90 / 53 & 3.49 & 3.34 & 0.14 & 0.10 & $-1.3$\phantom{0\%} & $-1.9$\phantom{0\%} \\
CSe &  & $-2437.99580$ & 169.51 & 1024.4 & 133 / 53 & 3.79 & 3.58 & 0.15 & 0.09 & $-0.2$\phantom{0\%} & $-0.8$\phantom{0\%} \\
\midrule
MAD &  &  &  &  &  & 5.58 & 5.21 & 0.22 & 0.08 & 0.25\% & 0.16\% \\
\midrule
H$_2$ & cc-pVQZ & $-1.17384$ & 74.18 & 4404.2 & 63 / 59 & 0.04 & 0.04 & 0.01 & 0.01 & $-0.8$\phantom{0\%} & $-0.9$\phantom{0\%} \\
HF &  & $-100.37487$ & 91.63 & 4161.5 & 95 / 80 & 1.69 & 1.69 & $-0.01$ & $-0.01$ & 0.8\phantom{0\%} & 0.6\phantom{0\%} \\
LiF &  & $-107.30208$ & 157.75 & 905.2 & 130 / 104 & 1.88 & 1.81 & 0.00 & $-0.02$ & 0.7\phantom{0\%} & 0.6\phantom{0\%} \\
N$_2$ &  & $-109.40586$ & 110.02 & 2356.0 & 129 / 103 & 1.47 & 1.43 & 0.01 & 0.01 & 0.2\phantom{0\%} & 0.3\phantom{0\%} \\
F$_2$ &  & $-199.36248$ & 141.30 & 920.5 & 127 / 101 & 3.57 & 3.55 & $-0.01$ & $-0.01$ & 0.6\phantom{0\%} & 0.7\phantom{0\%} \\
Cl$_2$ &  & $-919.47771$ & 200.28 & 554.6 & 157 / 101 & 2.00 & 1.97 & 0.02 & 0.02 & $-0.1$\phantom{0\%} & $-0.1$\phantom{0\%} \\
CO &  & $-113.18949$ & 113.13 & 2164.3 & 129 / 103 & 1.58 & 1.55 & 0.01 & 0.01 & 0.2\phantom{0\%} & 0.2\phantom{0\%} \\
CS &  & $-435.72096$ & 154.33 & 1278.8 & 144 / 103 & 1.18 & 1.16 & 0.02 & 0.02 & $-0.4$\phantom{0\%} & $-0.3$\phantom{0\%} \\
CSe &  & $-2438.01772$ & 169.07 & 1032.1 & 200 / 103 & 1.39 & 1.34 & 0.04 & 0.03 & $-1.0$\phantom{0\%} & $-0.7$\phantom{0\%} \\
\midrule
MAD &  &  &  &  &  & 1.65 & 1.62 & 0.01 & 0.02 & 0.04\% & 0.03\% \\
\bottomrule
\end{tabular}%
}
\end{table*}

The more complete vcor approach, which includes valence virtuals explicitly, yields results comparable to the correlation-consistent approach with contracted basis functions (con). Table~\ref{tab::nonrel_results} shows that vcor on the average improves upon con, in most cases providing smaller deviations relative to the uncontracted reference than con. For bond lengths, an exception occurs only for the very small bond length deviations found for cc-pVQZ in LiF, which will be insignificant for most practical purposes. For this case of Li in LiF we note that the valence orbitals that are added should also include the empty 2p orbitals: leaving these out and working with a 2s valence leads to results inbetween the cor and vcor results. For harmonic frequencies the picture is more mixed, but also here the vcor approach gives smaller mean absolute deviations than the con method. In the SI we furthermore report calculations on the same set of molecules using the cc-pCVnZ series of basis sets and inclusion of core correlation. This yields a similar picture, deviations with respect to the unc reference results are overall smaller for vcor than for con. With the proper definition of valence space, the vcor method can therefore serve as a replacement for the conventional contraction approach, allowing for more flexibility in the SCF stage of the calculation, while still obtaining a virtual space reduction that helps to make correlation calculations more computationally efficient.

\begin{table}[hbt!]
\caption{\label{tab::nonrel_clusters} Non-relativistic CCSD(T) interaction energies of the cyclic $S_4$ water tetramer for the uncontracted reference (unc) as well as for the con and vcor methods, without (NoCP) and with (CP) counterpoise correction. The interaction energy is the energy of the tetramer minus four monomer energies. All values given in kJ/mol.}
\begin{tabular}{llccc}
\toprule
Basis & & E$_{int}$(unc) & E$_{int}$(con) & E$_{int}$(vcor) \\
\midrule
cc-pVDZ & NoCP & $-167.20$ & $-160.31$ & $-165.34$ \\
 & CP & $-101.26$ & $-93.27$ & $-100.34$ \\
\addlinespace
aug-cc-pVDZ & NoCP & $-116.38$ & $-120.74$ & $-121.04$ \\
 & CP & $-103.74$ & $-101.25$ & $-102.80$ \\
 \addlinespace
cc-pVTZ & NoCP & $-137.48$ & $-138.28$ & $-138.14$ \\
 & CP & $-108.29$ & $-107.93$ & $-107.93$ \\
\addlinespace
aug-cc-pVTZ & NoCP & $-119.42$ & $-121.74$ & $-121.90$ \\
 & CP & $-112.44$ & $-112.34$ & $-112.43$ \\
\bottomrule
\end{tabular}
\end{table}

To check the performance of the vcor method in studying interaction energies we next looked at hydrogen bonding interactions in small water clusters. We took the lowest energy tetramer structure ($S_4$) as optimized at the MP2 level of theory by Howard et al. \cite{10.1021/acs.jctc.5b00225} and computed the total interaction energy as well as the decomposition thereof in terms of 2-, 3- and 4-body interactions.  The results, summarized in Table~\ref{tab::nonrel_clusters}, illustrate the importance of applying counterpoise corrections and including diffuse functions in the basis sets. Relative to con, the vcor method stays closer to the unc results if the CP correction is applied. For the small cc-pVDZ basis it furthermore inherits the strong overestimation of interaction energies due to basis set superposition errors (BSSE) if the counterpoise correction is not applied. The many-body decomposition provided in the supplementary material shows that 3- and 4-body interactions are quickly converged when augmented basis sets are used, while the 2-body interaction has pronounced BSSE in the cc-pVDZ basis. As an experiment, we also carried out calculations with the augmented basis sets in which only level-0 correlating functions were added with the vcor method. With counterpoise correction, these results are rather close to the corresponding non-augmented contracted basis results, indicating that the diffuse functions, although primarily intended to describe polarization, provide a non-negligible contribution in converging the correlation energy. This application, while in this case not useful for practical purposes, shows the flexibility of the scheme for studying the effect of different parts of the basis set for describing correlation.  

The water tetramer calculations also serve to illustrate the computational efficiency of the three approaches. For a a 64-core compute node we can consider the aug-cc-pVTZ basis and the five symmetry-unique subsystems that are needed to define the full many-body expansion. Calculations on these systems took 12,243 s (con) and 12,130 s (vcor), against 27,732 s for unc, a speed-up of about 2.3. In the uncontracted calculation the perturbative triples correction is the most expensive step at 3024 s, about 40$\%$ of the tetramer run time, as expected from its $O(o^3v^4)$ scaling.  Both reduced schemes for counterpoise-corrected aug-cc-pVTZ, which reproduce the unc interaction energy to within 0.1 kJ/mol (Table ~\ref{tab::nonrel_clusters}), are therefore able to achieve significant speedup relative to the unc calculation. Similar speedups apply for other calculations with vcor/con relative to uncontracted calculations. As shown in Table \ref{tab::nonrel_results} one has, in particular for double zeta calculations, a strong reduction in the number of virtuals employed in the correlation calculation. 

\subsection{Relativistic results}

\begin{table*}[t]
\centering
\small
\setstretch{1}
%\captionsetup{font=scriptsize}
\caption{\label{tab::rel_results} Total energy $E$ ($E_\textrm{h}$), equilibrium bond length $R_e$ (pm) and harmonic frequency $\omega_e$ (cm$^{-1}$) of the carbon monochalcogenides in uncontracted (unc) relativistic (Dirac--Coulomb) CCSD(T) calculations with the Dyall basis sets, and the errors $\Delta E$ (m$E_\textrm{h}$), $\Delta R_e$ (pm) and $\Delta\omega_e$ (cm$^{-1}$) relative to them of the energy threshold truncation (ethr) and valence-correlation projection (vcor) calculations.
$N_\mathrm{virt}$: number of virtual spinors of the unc / ethr / vcor calculations. $^\ddagger$The X2C-MMF Hamiltonian is used.}
\resizebox{\textwidth}{!}{%
\begin{tabular}{llrrrcrrrrrr}
\toprule
 & & \multicolumn{3}{c}{unc} & & \multicolumn{2}{c}{$\Delta E$} & \multicolumn{2}{c}{$\Delta R_e$} & \multicolumn{2}{c}{$\Delta\omega_e$}\\
\cmidrule(lr){3-5}\cmidrule(lr){7-8}\cmidrule(lr){9-10}\cmidrule(lr){11-12}
Molecule & Basis & $E$ & $R_e$ & $\omega_e$ & $N_\mathrm{virt}$ & ethr & vcor & ethr & vcor & ethr & vcor\\
\midrule
CO   & DZ      & $-113.18009$ & 114.03 & 2116.9 & 118 / 44 / 42 & 82.49 & 42.21 & $-0.45$ & 0.12 & 78.6 & 5.2 \\
     & TZ      & $-113.24376$ & 113.43 & 2152.2 & 204 / 104 / 106 & 45.94 & 17.59 & 0.05 & 0.04 & $-7.0$ & $-1.7$ \\
     & QZ      & $-113.26412$ & 113.12 & 2162.8 & 322 / 204 / 206 & 16.88 & 3.52 & 0.06 & $-0.05$ & 9.5 & 7.4 \\
\addlinespace[3pt]
     & DZ aug  & $-113.19162$ & 114.37 & 2090.8 & 154 / 78 / 78 & 78.44 & 38.65 & 0.21 & $-0.03$ & 7.1 & 7.0 \\
     & TZ aug  & $-113.24728$ & 113.52 & 2144.7 & 268 / 168 / 170 & 42.24 & 15.57 & 0.16 & 0.01 & $-6.5$ & 0.6 \\
     & QZ aug  & $-113.26569$ & 113.16 & 2159.5 & 422 / 304 / 306 & 16.23 & 2.29 & 0.06 & 0.01 & 4.4 & 0.3 \\
\midrule
CS   & DZ      & $-436.75876$ & 156.17 & 1257.2 & 126 / 42 / 42 & 35.43 & 16.50 & 0.19 & 0.34 & 2.3 & $-3.2$ \\
     & TZ      & $-436.83809$ & 154.78 & 1271.8 & 220 / 104 / 106 & 12.81 & 7.22 & 0.36 & 0.10 & 3.5 & $-1.1$ \\
     & QZ      & $-436.85815$ & 154.23 & 1278.4 & 346 / 206 / 206 & 4.82 & 2.07 & 0.15 & 0.01 & 0.8 & 0.7 \\
\addlinespace[3pt]
     & DZ aug  & $-436.77106$ & 156.44 & 1244.7 & 162 / 78 / 78 & 31.65 & 15.07 & 0.49 & 0.31 & $-13.1$ & $-2.5$ \\
     & TZ aug  & $-436.84170$ & 154.84 & 1268.6 & 284 / 174 / 170 & 7.27 & 6.63 & 0.21 & 0.08 & $-4.6$ & $-0.6$ \\
     & QZ aug  & $-436.85957$ & 154.27 & 1276.9 & 446 / 306 / 306 & 4.59 & 1.71 & 0.15 & 0.02 & 1.1 & $-0.1$ \\
\midrule
CSe  & DZ      & $-2466.67011$ & 169.60 & 1017.1 & 188 / 42 / 42 & 37.78 & 19.42 & 0.33 & 0.54 & $-2.1$ & $-5.0$ \\
     & TZ      & $-2466.76173$ & 169.00 & 1022.3 & 316 / 104 / 106 & 14.01 & 7.47 & $-0.07$ & 0.15 & 14.5 & $-0.4$ \\
     & QZ      & $-2466.77968$ & 168.60 & 1030.6 & 464 / 212 / 206 & 4.19 & 2.08 & 0.15 & 0.01 & 1.4 & 0.4 \\
\addlinespace[3pt]
     & DZ aug  & $-2466.68250$ & 169.84 & 1009.3 & 224 / 78 / 78 & 32.64 & 18.34 & 0.63 & 0.55 & $-10.9$ & $-4.8$ \\
     & TZ aug  & $-2466.76537$ & 169.06 & 1020.9 & 380 / 174 / 170 & 7.52 & 6.85 & 0.22 & 0.11 & 5.3 & $-0.7$ \\
     & QZ aug  & $-2466.78114$ & 168.65 & 1029.4 & 564 / 308 / 306 & 5.27 & 1.63 & 0.19 & 0.02 & $-0.2$ & $-0.4$ \\
\midrule
CTe  & DZ      & $-6831.73975$ & 192.71 & 833.4 & 236 / 46 / 42 & 24.77 & 18.88 & 0.44 & 0.60 & $-1.6$ & $-5.6$ \\
     & TZ      & $-6831.80571$ & 192.05 & 843.6 & 366 / 110 / 106 & 9.23 & 7.10 & 0.36 & 0.21 & 1.8 & $-2.5$ \\
     & QZ      & $-6831.82281$ & 191.54 & 851.0 & 526 / 210 / 206 & 7.12 & 2.05 & 0.21 & 0.04 & $-3.1$ & 0.9 \\
\addlinespace[3pt]
     & DZ aug$^\ddagger$ & $-6831.75165$ & 192.90 & 830.5 & 272 / 78 / 78 & 34.29 & 17.54 & 0.98 & 0.56 & $-20.4$ & $-4.8$ \\
     & TZ aug$^\ddagger$ & $-6831.80983$ & 192.15 & 842.3 & 430 / 174 / 170 & 8.57 & 6.33 & 0.32 & 0.21 & $-1.5$ & $-4.0$ \\
     & QZ aug$^\ddagger$ & $-6831.82443$ & 191.61 & 849.7 & 626 / 318 / 306 & 4.93 & 1.55 & 0.20 & 0.04 & $-4.0$ & 0.5 \\
\bottomrule
\end{tabular}%
}
\end{table*}

To show the relativistic approach, we first consider the carbon monochalcogenide series (CX, X = O, S, Se, Te). We employed the reoptimized Dyall sets with modifications relative to the originally published sets as described in section \ref{Methodology}. We used the Dirac-Coulomb Hamiltonian, including all integral classes (LL, SL and SS) explicitly, utilizing the molecular mean field X2C approximation\cite{SikkemaIlias2009qhu} for the largest calculations that were otherwise not feasible on our locally available compute clusters. We considered three types of calculations, with the unc(ontracted) calculation again serving as the reference to judge different schemes to truncate the virtual space. The vcor method was used with the FW-procedure described in the Theory section and compared to truncating the virtual space via energy selection. In this approach, labeled ethr, we define energy thresholds to correlate exactly the same number of occupied orbitals with a number of virtual orbitals that matches as closely as possible the number of virtuals used in the vcor approach. In contrast to the comparison done with the nonrelativistic con approach, we cannot define an exact match with vcor. This is due to the problems of the truncation scheme that we discussed in the Introduction: the energy of virtual orbitals is distance-dependent and virtuals of different orbital character may cross or mix over the bond distance region that is considered. To make the comparison as fair as possible, we selected the energy threshold such that the number of virtuals a) remained constant, b) matched as closely as possible the number of orbitals used by vcor. The procedure is similar to what is usually done in the DIRAC program, but has the disadvantage that all orbital energies should be known at all distances before starting the correlation calculations.

\begin{figure}[htbp] 
\centering 
\includegraphics[width=1.0\textwidth]{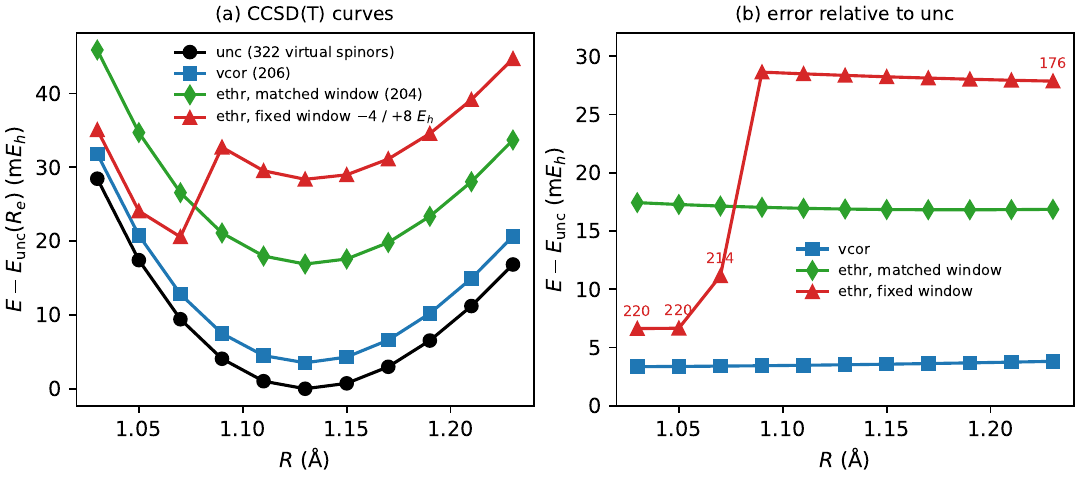}
\caption{Potential energy curves for relativistic CCSD(T) calculations on CO with the dyall.qz-0 basis.} 
\label{fig:ethr_failure}
\end{figure}

Results are presented in Table \ref{tab::rel_results}. For the valence correlated data we can also compare with the nonrelativistic data presented in Table \ref{tab::nonrel_results} that were done with cc-pVNZ basis set family. If we also use this basis in the relativistic case, results (provided as supplementary information) are very comparable, showing that relativistic effects are minor for these light systems. The relatively small errors are, however, somewhat misleading as these basis sets lack the tight functions needed to describe relativistic effects properly. The Dyall sets are significantly larger, adding one tight s-shell and two tight p-shells and thereby give rise to more converged energies, but also significantly larger truncation errors when compared to an unc reference. Comparing the vcor approach with the ethr truncation scheme, we see that the vcor energies are closer to the unc reference. The larger fraction of correlation energy on average captured by vcor leads to overall smaller deviations in the bond lengths and harmonic frequencies that are obtained, although there are some exceptions that should be mentioned. For the DZ basis, the ethr method performs relatively well, in three out of four cases giving bond lengths slightly closer to the unc reference than vcor. For the QZ and all augmented basis sets, vcor stays closer to the unc reference. This is caused by the undesirable bias on spinors with large mean radii due to selection of only low energy spinors by the ethr method (see Figure \ref{fig:Se_meanr}). The other disadvantage of the ethr method that was mentioned in the Introduction is illustrated in Figure \ref{fig:ethr_failure} for a calculation on the CO molecule with the dyall.4z0 basis. With fixed energy thresholds and the default gap threshold (1 Hartree) of the Dirac software, the number of virtuals selected varies greatly as a function of distance leading to a discontinuous potential energy curve (indicated in red with triangular markers). This could be remedied by carefully selecting the upper and lower energy thresholds and reducing the gap threshold value (green curve). Nevertheless, in many cases it is difficult to \textit{a priori} define a consistent energy threshold that keeps the same number and type of correlating orbitals over the range of the potential energy curve that was computed. Typical production calculations\cite{StralenVisscher2002h7, FossgaardSaue2003y2, GomesVisscher2004, DenisBorschevsky2019} with this method therefore apply higher cut-offs than used here with a significantly larger number of virtual orbitals that are kept. With the current low, necessarily molecule-specific, thresholds, we encounter more difficulties than with vcor. An example is CTe, where it was impossible to find a consistent threshold for the ethr method such that the number of virtuals matched the constant vcor number. Also with a loosened comparison criterion, potential energy curves were more noisy due to change of virtual space characters as a function of distance. Not reported in this paper, but tried for some molecules was the still simpler approach of fixing the number of virtuals to use beforehand. This also led to discontinuous potential curves that were impossible to fit.

\begin{table*}[t]
\centering
\small
\setstretch{1}
%\captionsetup{font=scriptsize}
\caption{\label{tab::rel_halogens} 
Total energy $E$ ($E_\textrm{h}$), equilibrium bond length $R_e$ (pm) and harmonic frequency $\omega_e$ (cm$^{-1}$) of  F$_2$, Cl$_2$, Br$_2$ and I$_2$ in  uncontracted (unc) relativistic (Dirac--Coulomb) CCSD(T) calculations with the Dyall basis sets, and the errors $\Delta E$ (m$E_\textrm{h}$), $\Delta R_e$ (pm), and $\Delta\omega_e$ (cm$^{-1}$) relative to them of the energy threshold truncation (ethr) and valence-correlation projection (vcor) calculations.
$N_\mathrm{virt}$: number of virtual spinors of the unc / ethr / vcor calculations. $^\ddagger$The X2C-MMF Hamiltonian is used.
}
\resizebox{\textwidth}{!}{%
\begin{tabular}{llrrrcrrrrrr}
\toprule
 & & \multicolumn{3}{c}{unc} & & \multicolumn{2}{c}{$\Delta E$} & \multicolumn{2}{c}{$\Delta R_e$} & \multicolumn{2}{c}{$\Delta\omega_e$}\\
\cmidrule(lr){3-5}\cmidrule(lr){7-8}\cmidrule(lr){9-10}\cmidrule(lr){11-12}
Molecule & Basis & $E$ & $R_e$ & $\omega_e$ & $N_\mathrm{virt}$ & ethr & vcor & ethr & vcor & ethr & vcor\\
\midrule
F$_2$   & DZ      & $-199.40697$ & 143.87 & 838.0 & 114 / 44 / 38 & 99.10 & 96.99 & $-2.21$ & 1.21 & 64.5 & $-31.6$ \\
     & TZ      & $-199.51642$ & 141.57 & 913.8 & 198 / 102 / 102 & 66.43 & 34.57 & $-2.50$ & $-1.18$ & 60.6 & 29.2 \\
     & QZ      & $-199.55418$ & 141.24 & 921.4 & 318 / 206 / 202 & 18.07 & 10.61 & $-0.14$ & $-0.40$ & 20.0 & 12.1 \\
\addlinespace[3pt]
     & DZ aug  & $-199.44123$ & 143.49 & 873.7 & 150 / 70 / 74 & 138.10 & 91.66 & 1.28 & 0.53 & $-20.6$ & $-6.5$ \\
     & TZ aug  & $-199.52822$ & 141.96 & 906.6 & 262 / 170 / 166 & 43.35 & 18.83 & $-1.53$ & $-0.66$ & 35.4 & 19.1 \\
     & QZ aug  & $-199.55925$ & 141.38 & 919.8 & 418 / 306 / 302 & 16.43 & 6.08 & $-0.08$ & $-0.18$ & 14.1 & 5.2 \\
\midrule
Cl$_2$  & DZ      & $-922.18762$ & 204.76 & 519.5 & 130 / 38 / 38 & 19.89 & 14.19 & 0.41 & 0.38 & $-4.0$ & $-3.6$ \\
     & TZ      & $-922.35067$ & 201.67 & 541.5 & 230 / 102 / 102 & 10.48 & 6.84 & 0.18 & 0.14 & $-1.0$ & 0.1 \\
     & QZ      & $-922.39198$ & 200.35 & 553.8 & 366 / 202 / 202 & 6.19 & 3.68 & 0.04 & 0.07 & 0.5 & 0.0 \\
\addlinespace[3pt]
     & DZ aug  & $-922.21497$ & 205.46 & 511.0 & 166 / 74 / 74 & 18.40 & 13.50 & 0.39 & 0.39 & $-3.6$ & $-3.3$ \\
     & TZ aug  & $-922.35945$ & 201.95 & 536.9 & 294 / 166 / 166 & 9.86 & 6.36 & 0.15 & 0.11 & $-0.6$ & 0.1 \\
     & QZ aug  & $-922.39544$ & 200.45 & 552.0 & 466 / 302 / 302 & 5.88 & 3.10 & 0.03 & 0.02 & 0.6 & 0.4 \\
\midrule
Br$_2$  & DZ      & $-5210.26300$ & 234.24 & 291.8 & 254 / 38 / 38 & 20.35 & 19.23 & 0.25 & 0.48 & $-0.5$ & $-1.5$ \\
     & TZ      & $-5210.45173$ & 230.72 & 315.0 & 414 / 102 / 102 & 11.18 & 6.93 & 0.34 & 0.32 & $-1.2$ & $-0.9$ \\
     & QZ      & $-5210.48875$ & 229.75 & 321.6 & 602 / 202 / 202 & 6.45 & 3.15 & 0.12 & 0.08 & 0.2 & 0.1 \\
\addlinespace[3pt]
     & DZ aug$^\ddagger$ & $-5210.28644$ & 234.97 & 287.7 & 290 / 74 / 74 & 17.23 & 18.15 & 0.39 & 0.46 & $-1.4$ & $-0.9$ \\
     & TZ aug$^\ddagger$ & $-5210.45876$ & 230.95 & 312.7 & 478 / 166 / 166 & 10.27 & 6.41 & 0.30 & 0.30 & $-1.0$ & $-0.8$ \\
     & QZ aug$^\ddagger$ & $-5210.49191$ & 229.85 & 320.9 & 702 / 302 / 302 & 6.08 & 2.78 & 0.07 & 0.04 & 0.3 & 0.1 \\
\midrule
I$_2$   & DZ      & $-14231.81448$ & 276.63 & 186.4 & 346 / 38 / 38 & 24.88 & 17.47 & 0.34 & 0.53 & 0.3 & $-1.1$ \\
     & TZ      & $-14231.94340$ & 271.36 & 205.1 & 522 / 102 / 102 & 10.97 & 5.65 & 0.38 & 0.45 & $-1.0$ & $-1.0$ \\
     & QZ      & $-14231.97982$ & 270.03 & 209.9 & 726 / 202 / 202 & 7.15 & 2.82 & 0.25 & 0.14 & $-0.2$ & 0.0 \\
\addlinespace[3pt]
     & DZ aug$^\ddagger$ & $-14231.82995$ & 277.01 & 185.2 & 382 / 74 / 74 & 19.95 & 15.27 & 0.51 & 0.54 & $-0.8$ & $-0.8$ \\
     & TZ aug$^\ddagger$ & $-14231.95046$ & 271.58 & 203.4 & 586 / 166 / 166 & 9.81 & 5.15 & 0.35 & 0.42 & $-0.8$ & $-0.9$ \\
     & QZ aug$^\ddagger$ & $-14231.98262$ & 270.13 & 209.4 & 826 / 302 / 302 & 6.59 & 2.63 & 0.15 & 0.10 & 0.1 & 0.0 \\
\bottomrule
\end{tabular}%
}
\end{table*}

As an additional check at the relativistic 4C / X2C-MMF level of theory we next considered the halogen series. Results are shown in Table \ref{tab::rel_halogens} and give overall the same picture as seen in the chalcogenide series. In contrast to the black-box vcor calculations that could be set up and run without supervision, the ethr calculations again required careful checking of the energy gaps that can be used to define energy thresholds. For this halogen series, the relatively poor performance of vcor for the fluorine molecule is due to the choice of correlating exponents. In the optimization of the Dyall basis sets, the goal has been to first guarantee a good Hartree-Fock energy and subsequently select the best correlating functions from this source set. This leads to functions that are more diffuse than the ones in the Dunning set, where functions were optimized for correlation at the expense of providing converged Hartree-Fock energies for this basis set size. As the vcor scheme need not necessarily select correlating primitives from the SCF set it is possible to get both good SCF energies and correlation energies. To demonstrate this point, we performed a test in which the cc-pV$N$Z correlating primitives were projected on the corresponding dyall.$N$Z basis. This use of correlating functions that are not explicitly listed in the primitive basis, but are (largely) in the space spanned by the basis is possible as already mentioned in the Theory section. The results are much closer to the unc reference, with errors amounting to $-0.05$, $-0.24$, $-0.04$ pm, and $-4.2$, 6.5, 2.1 cm$^{-1}$ for the DZ, TZ, and QZ valence correlation calculations, respectively. The fraction of the unc correlation energy recovered rises from 79.5\% to 87.4\% at DZ and from 93.8\% to 97.0\% at TZ. For QZ the original Dyall set already covered 98.2\%, this became 99\%.

\begin{table}[t]
\centering
\footnotesize
\setlength{\tabcolsep}{4pt}
\caption{\label{tab::cbs_exp_Re} Equilibrium bond length $R_e$ (pm) of the relativistic CCSD(T) vcor calculations in the QZ basis and at the basis-set limit (CBS), compared to experiment (NIST WebBook).
}
\begin{tabular}{lrrrr}
\toprule
Molecule & QZ & CBS & Exp. & CBS$-$Exp.\\
\midrule
\multicolumn{5}{l}{\emph{Valence (level 0)}}\\
CO     & 113.1 & 112.9 & 112.8 & 0.0 \\
CS     & 154.2 & 153.9 & 153.5 & 0.4 \\
CSe    & 168.6 & 168.3 & 167.6 & 0.7 \\
CTe    & 191.6 & 191.3 & -- & -- \\
F$_2$  & 140.8 & 141.2 & 141.2 & 0.0 \\
Cl$_2$ & 200.4 & 199.8 & 198.8 & 1.0 \\
Br$_2$ & 229.8 & 229.1 & 228.1 & 1.0 \\
I$_2$  & 270.2 & 269.3 & 266.6 & 2.7 \\
\midrule
\multicolumn{5}{l}{\emph{Augmented (level 0,+1)}}\\
CO     & 113.2 & 113.0 & 112.8 & 0.1 \\
CS     & 154.3 & 154.0 & 153.5 & 0.5 \\
CSe    & 168.7 & 168.4 & 167.6 & 0.8 \\
CTe    & 191.7 & 191.3 & -- & -- \\
F$_2$  & 141.2 & 141.2 & 141.2 & 0.0 \\
Cl$_2$ & 200.5 & 199.7 & 198.8 & 0.9 \\
Br$_2$ & 229.9 & 229.2 & 228.1 & 1.1 \\
I$_2$  & 270.2 & 269.4 & 266.6 & 2.7 \\
\bottomrule
\end{tabular}
\end{table}

\begin{table}[t]
\centering
\footnotesize
\setlength{\tabcolsep}{4pt}
\caption{\label{tab::cbs_exp_we} Harmonic frequency $\omega_e$ (cm$^{-1}$) of the relativistic CCSD(T) vcor calculations in the QZ Dyall basis and at the basis-set limit (CBS), compared to experiment (NIST WebBook).
}
\begin{tabular}{lrrrr}
\toprule
Molecule & QZ & CBS & Exp. & CBS$-$Exp.\\
\midrule
\multicolumn{5}{l}{\emph{Valence (level 0)}}\\
CO     & 2170 & 2182 & 2170 & 13 \\
CS     & 1279 & 1284 & 1285 & $-1$ \\
CSe    & 1031 & 1036 & 1035 & 1 \\
CTe    & 852 & 858 & -- & -- \\
F$_2$  & 934 & 927 & 917 & 11 \\
Cl$_2$ & 554 & 560 & 560 & 1 \\
Br$_2$ & 322 & 326 & 325 & 1 \\
I$_2$  & 210 & 214 & 215 & $-1$ \\
\midrule
\multicolumn{5}{l}{\emph{Augmented (level 0,+1)}}\\
CO     & 2160 & 2168 & 2170 & $-2$ \\
CS     & 1277 & 1281 & 1285 & $-4$ \\
CSe    & 1029 & 1034 & 1035 & $-1$ \\
CTe    & 850 & 857 & -- & -- \\
F$_2$  & 925 & 924 & 917 & 8 \\
Cl$_2$ & 552 & 561 & 560 & 1 \\
Br$_2$ & 321 & 326 & 325 & 1 \\
I$_2$  & 209 & 214 & 215 & $-1$ \\
\bottomrule
\end{tabular}
\end{table}

The Dyall sets are designed to provide a regular convergence to the basis set limit by increasing the cardinal number of the basis set, so it is interesting to compare both the QZ results and the result of basis set extrapolation to experimental data. These results are given in Tables \ref{tab::cbs_exp_Re} and \ref{tab::cbs_exp_we}.  For the bond lengths we notice the importance of core-valence correlation for iodine: not correlating the electrons in 4s, 4p and 4d shells leads to a bond length too long by 2.7 pm. This is consistent with earlier findings for heavy halogens\cite{GomesVisscher2004}. We plan to study the effect of core correlation in heavy elements in more detail in a dedicated paper, similar to what has been done for lighter elements with nonrelativistic methods and basis sets\cite{WoonDunning1995, martin1995effect-01e, bak2001accurate-5c3, HeckertGauss2006}. We further note that obtaining accurate bond lengths requires inclusion of the Breit interaction, which lengthens bonds by including additional repulsion\cite{visscherdyall1996}, as well higher-order electron correlation and QED effects\cite{sunaga20224-component-b18}. 

For vibrational frequencies we observe for the CO molecule also at the extrapolated limit a noticeable effect of inclusion of diffuse functions. This is likely a limitation of the extrapolation procedure that we used with a two-point extrapolation based on the TZ and QZ results. While the difference between the augmented and non-augmented set is reduced for TZ (7.5 cm$^{-1}$) relative to DZ (26.1 cm$^{-1}$), it is still substantial at TZ level indicating that (aug-)TZ may be too far from the basis set limit to allow for reliable extrapolation. An effect of comparable magnitude (resp. 9 and 40 cm$^{-1}$) was found for the correlation consistent series by Peterson and Dunning\cite{peterson1997co-401}. They show that the effect of diffuse functions only slowly diminishes upon increasing the cardinal number, with a difference of 1.2 cm$^{-1}$ between the augmented and non-augmented set still for the 5Z basis. Diffuse functions are also known to be important for F$_2$\cite{HeckertGauss2006}, but the difference is there less pronounced. For this molecule a substantial effect (–12 cm$^{-1}$) of including higher excitations in the coupled cluster expansion is reported\cite{tew2007basis-618}. These are likely responsible for the overestimation seen with respect to the experimental value.

\section{DISCUSSION}

While the new vcor method clearly improves upon the energy thresholding approach for valence correlation, tests of the use of the method to obtain core correlation proved to be unsatisfactory. As we saw by comparing the cor approach with the vcor approach, it turned out to be essential to ensure a correct description of the tight parts of the valence virtuals in the final correlating space that is used. For core correlation, improvement of the current scheme is likely possible by analysing in more detail the contribution of the tight primitive functions contained in the uncontracted basis and serving to describe the nodal structure of the orbitals. We are currently working on this analysis, but would not like to postpone the release of the already very useful valence correlation approach and plan to address use in core correlation calculations in a dedicated follow-up paper.

For operational reasons we could unfortunately not compare the current scheme to the use of MP2 natural orbitals\cite{yuan2022assessing-c6a, surjuse2022low-cost-2da}, in which a full MP2 calculation is to be carried out first and truncation is done on basis of natural orbital occupation numbers. While this approach is available in Dirac, it cannot yet use point group symmetry to reduce the computational effort and was therefore not feasible for the largest calculations done in this study. However, truncation based on a cutoff on the natural orbital occupation numbers is not very different in principle from the commonly used energy cutoff, and would not address the consistency of the correlating space across a potential energy surface.

\section{CONCLUSIONS AND OUTLOOK}

A flexible scheme to define a set of correlating virtual orbitals in uncontracted calculations is presented. The functions added to the occupied or minimal valence virtual space can be chosen to correlate the valence orbitals, the outer core orbitals, or the inner core orbitals.
When used for valence correlation calculations the scheme performs better than using a contracted basis set (which has the same correlating space), and in particular for smaller basis sets. The improvement is due to the use of orbitals defined in terms of an uncontracted molecular SCF calculation, thus avoiding contraction errors due to atomic contracted basis sets.

The method can be used to define a consistent set of correlating virtuals over a potential energy curve. This avoids the complications with energy cutoffs caused by canonical virtuals crossing the cutoff when the geometry changes, thus changing the content of the correlating set. This is particularly important in relativistic calculations, in which orbital levels are split by spin-orbit coupling and it is possible to choose a cutoff that is between the spin-orbit components at some geometries but not others. 
In addition to the consistency of the correlating set, the advantage of the vcor approach over these thresholding approaches is its black box nature. The definition of the correlating primitive functions (source set) is done at the basis set design stage and requires only the knowledge of the number of electrons or shells correlated for a particular atom at runtime.
In this work, the correlating functions were defined as a selection from a source set based on MR-SDCI calculations, like for the correlation consistent basis sets, but in future work we plan to also explore other options.

The approach to the choice of the correlating virtuals could also be applied to the choice of the occupied orbitals to correlate. As the set of correlating atomic primitives is chosen for correlation of particular atomic orbitals, these atomic orbitals could be defined along with the correlating primitives, for example by maximal overlap of the molecular orbitals with the atomic orbitals. This could be done by using the intrinsic atomic orbitals approach\cite{KniziaKnizia2013otf,senjean2021generalization-408} to identify the orbitals, along with a predefined count of atomic orbitals of each angular momentum to be correlated. An example of where this could be useful is in the 5d block, where the 4f orbital is energetically between the 5s and the 5p. If one wants to correlate the 5s and 5p but not the 4f, choosing the orbitals based on maximum overlap with defined atomic orbitals would address this problem.

The proposed scheme of defining the correlation space after an SCF in uncontracted basis is particularly flexible, with many possible uses.
Besides using the scheme for core correlation, which we plan to address in a follow-up paper, the flexibility of the current scheme also allows for local correlation approaches. After localizing the occupied orbitals, correlating functions can be defined on a per-atom basis to restrict the correlation to particular regions of the molecule. This is similar to but operationally somewhat simpler than the definition of reference hard virtuals currently included in the Rose code\cite{sen2023characterization-6db}.  An example for which such an approach would be useful are metal complexes, where only the atoms that coordinate to the metal (or are strongly associated with them), need to be correlated. For example, in an acetate complex, the carboxyl group would be included in the correlation treatment, but the methyl attached to the carbon might not.
Another possible use is in core spectroscopy, where it might be useful to correlate the core shell that is excited, and the valence shell, without correlating the shells in between. The correlated calculation could include only the correlating functions for the specified shells.

In the form presented here, our scheme provides the equivalent of a calculation with contracted basis functions that can be used in relativistic 4-component calculations, where use of contracted basis functions is not viable. The new implementation and basis set definitions will be made available in the 2027 release of the open-source Dirac program.

\section*{Supplementary Material}
In the supplementary material, we have added results of additional calculations that support and/or complement the findings of this article.

\section*{Author Declarations}
\subsection*{Conflict of Interest}
The authors have no conflicts to disclose.
\subsection*{Author Contributions}
K. G. D., B. S.,  and L. V. contributed to this work in different ways. A Contribution Role Taxonomy (CRediT) statement is given below in accordance with the NISO standard.\\\\
\textbf{Kenneth G. Dyall}: Conceptualization (equal); Data curation (equal); Formal analysis; Methodology (equal); Project administration (equal); Resources (supporting); Software (supporting); Visualization (equal);  Writing – original draft(equal); Writing – review \& editing (equal).\\
\textbf{Bruno Senjean}: Software(supporting).\\
\textbf{Lucas Visscher}: Conceptualization (equal); Data curation (equal); Funding acquisition; Investigation; Methodology (equal); Project administration (equal); Resources (lead); Software(lead); Validation; Visualization (equal); Writing – original draft(equal); Writing – review \& editing (equal).

\section*{Acknowledgements}
We are grateful to E. H. Prinsen for providing data that led to an examination of the properties of the virtual orbitals as a function of cardinality and their relation to the use of cutoffs.

\section*{Data Availability Statement}
An archive containing the data reported in this paper will be placed on Zenodo.
The revised Dyall basis sets are available on Zenodo at 10.5281/zenodo.25266517.

\bibliography{cc_basis_refs,dyall_basis_refs,rel_basis_refs,references}

\section{Supplementary Information}
\noindent\textbf{Contents}
\begin{itemize}\raggedright
\item Table~\ref{tab::nonrel_results_cv}: nonrelativistic CCSD(T) results with the core-valence cc-pCV$X$Z basis sets (page~\pageref{tab::nonrel_results_cv})
\item Table~\ref{tab::nonrel_clusters_mbe}: many-body decomposition of the CCSD(T) interaction energy of the water tetramer (page~\pageref{tab::nonrel_clusters_mbe})
\item Table~\ref{tab::rel_nrbasis}: relativistic and nonrelativistic CCSD(T) calculations with the Dunning cc-pV$X$Z basis sets (page~\pageref{tab::rel_nrbasis})
\end{itemize}

\clearpage

%######## TABLE S1 #####
\begin{table*}[t]
\centering
\small
\caption{\label{tab::nonrel_results_cv} Core-valence cc-pCV$X$Z basis sets: total energy $E$ ($E_h$), equilibrium bond length $R_e$ (pm) and harmonic frequency $\omega_e$ (cm$^{-1}$) of the uncontracted (unc) nonrelativistic CCSD(T) calculations, and the errors of the contracted (con) and ROSE (vcor, levels 0 and $-1$) calculations relative to them: $\Delta E$ (m$E_h$), $\Delta R_e$ (pm) and $\Delta\omega_e$ (cm$^{-1}$). Frozen core: nothing frozen for H--F, only the 1s frozen for Cl and S. $N_\mathrm{virt}$: number of virtual orbitals: total (unc) / reduced (con and vcor, which have the same number). The MAD rows give mean absolute deviations over the molecules of each basis set ($\Delta E$ and $\Delta R_e$ absolute, $\Delta\omega_e$ in percent of $\omega_e$(unc)). The grids of distances bracket the minimum for all entries (11 points for CS, 13 points for the other molecules in TZ and QZ, 17 in DZ). The statistical uncertainty of the fit is below 0.1~cm$^{-1}$ for all frequencies except N$_2$ (TZ), where it is 0.16~cm$^{-1}$.}
\resizebox{\textwidth}{!}{%
\begin{tabular}{llrrrcrrrrrr}
\toprule
 & & \multicolumn{3}{c}{unc} & & \multicolumn{2}{c}{$\Delta E$} & \multicolumn{2}{c}{$\Delta R_e$} & \multicolumn{2}{c}{$\Delta\omega_e$}\\
\cmidrule(lr){3-5}\cmidrule(lr){7-8}\cmidrule(lr){9-10}\cmidrule(lr){11-12}
Molecule & Basis & $E$ & $R_e$ & $\omega_e$ & $N_\mathrm{virt}$ & con & vcor & con & vcor & con & vcor\\
\midrule
HF & cc-pCVDZ & $-100.30025$ & 91.28 & 4203.0 & 32 / 18 & 29.79 & 25.91 & 0.67 & 0.13 & $-51.1$\phantom{0\%} & $-16.2$\phantom{0\%} \\
LiF &  & $-107.27014$ & 156.10 & 957.2 & 54 / 30 & 37.31 & 32.02 & 1.75 & 0.88 & $-6.2$\phantom{0\%} & $-9.3$\phantom{0\%} \\
N$_2$ &  & $-109.38701$ & 111.45 & 2324.2 & 53 / 29 & 30.67 & 28.60 & 0.29 & 0.10 & 17.1\phantom{0\%} & 0.9\phantom{0\%} \\
F$_2$ &  & $-199.23678$ & 144.40 & 778.0 & 51 / 27 & 54.26 & 50.67 & 1.27 & 0.65 & 8.1\phantom{0\%} & $-5.5$\phantom{0\%} \\
Cl$_2$ &  & $-919.74536$ & 204.16 & 526.1 & 83 / 37 & 67.27 & 65.07 & 0.49 & 0.35 & $-13.5$\phantom{0\%} & $-5.4$\phantom{0\%} \\
CO &  & $-113.16794$ & 113.71 & 2135.2 & 53 / 29 & 33.23 & 30.30 & 0.57 & 0.16 & 11.6\phantom{0\%} & 1.5\phantom{0\%} \\
CS &  & $-435.89051$ & 156.18 & 1264.7 & 69 / 34 & 42.27 & 40.90 & 0.23 & 0.16 & 0.8\phantom{0\%} & $-1.7$\phantom{0\%} \\
\midrule
MAD &  &  &  &  &  & 42.11 & 39.07 & 0.75 & 0.35 & 0.98\% & 0.48\% \\
\midrule
HF & cc-pCVTZ & $-100.40505$ & 91.62 & 4181.3 & 66 / 52 & 5.14 & 3.85 & 0.05 & 0.04 & $-3.3$\phantom{0\%} & $-3.9$\phantom{0\%} \\
LiF &  & $-107.37537$ & 156.50 & 915.7 & 105 / 80 & 6.87 & 5.04 & 0.67 & 0.33 & $-13.6$\phantom{0\%} & $-8.4$\phantom{0\%} \\
N$_2$ &  & $-109.48869$ & 110.01 & 2360.7 & 103 / 79 & 6.27 & 5.19 & 0.05 & 0.03 & $-6.0$\phantom{0\%} & $-2.9$\phantom{0\%} \\
F$_2$ &  & $-199.42882$ & 141.32 & 925.4 & 101 / 77 & 9.73 & 7.47 & 0.01 & $-0.02$ & $-0.1$\phantom{0\%} & 0.2\phantom{0\%} \\
Cl$_2$ &  & $-920.04795$ & 200.41 & 551.2 & 151 / 101 & 10.20 & 9.98 & 0.04 & 0.03 & 0.5\phantom{0\%} & 0.6\phantom{0\%} \\
CO &  & $-113.27057$ & 113.22 & 2165.4 & 103 / 79 & 6.42 & 5.25 & 0.03 & 0.03 & $-2.2$\phantom{0\%} & $-0.9$\phantom{0\%} \\
CS &  & $-436.05079$ & 154.23 & 1280.9 & 128 / 91 & 7.29 & 6.89 & 0.08 & 0.06 & $-2.5$\phantom{0\%} & $-1.3$\phantom{0\%} \\
\midrule
MAD &  &  &  &  &  & 7.42 & 6.24 & 0.13 & 0.08 & 0.32\% & 0.20\% \\
\midrule
HF & cc-pCVQZ & $-100.43946$ & 91.57 & 4166.4 & 124 / 109 & 1.45 & 0.60 & 0.01 & 0.00 & $-0.1$\phantom{0\%} & 0.0\phantom{0\%} \\
LiF &  & $-107.41210$ & 156.33 & 916.5 & 188 / 162 & 1.64 & 0.79 & 0.05 & 0.05 & $-0.8$\phantom{0\%} & $-1.1$\phantom{0\%} \\
N$_2$ &  & $-109.52109$ & 109.80 & 2366.0 & 187 / 161 & 1.25 & 0.74 & 0.01 & 0.00 & $-0.3$\phantom{0\%} & 0.1\phantom{0\%} \\
F$_2$ &  & $-199.49092$ & 141.12 & 922.3 & 185 / 159 & 2.82 & 1.20 & 0.02 & $-0.01$ & 0.1\phantom{0\%} & 0.5\phantom{0\%} \\
Cl$_2$ &  & $-920.15632$ & 199.13 & 560.4 & 255 / 201 & 1.91 & 1.89 & 0.01 & 0.01 & $-0.4$\phantom{0\%} & $-0.3$\phantom{0\%} \\
CO &  & $-113.30474$ & 112.88 & 2174.5 & 187 / 161 & 1.39 & 0.77 & 0.01 & 0.00 & $-0.6$\phantom{0\%} & $-0.2$\phantom{0\%} \\
CS &  & $-436.10844$ & 153.67 & 1288.6 & 219 / 182 & 1.21 & 1.12 & 0.02 & 0.01 & $-0.2$\phantom{0\%} & $-0.1$\phantom{0\%} \\
\midrule
MAD &  &  &  &  &  & 1.67 & 1.01 & 0.02 & 0.01 & 0.03\% & 0.04\% \\
\bottomrule
\end{tabular}%
}
\end{table*}

\clearpage

%######## TABLE S2 #####
\begin{table*}[t]
\centering
\small
\caption{\label{tab::nonrel_clusters_mbe} Many-body decomposition of the non-relativistic CCSD(T) interaction energy of the cyclic $S_4$ water tetramer for the uncontracted reference (unc), the contracted basis (con) and the valence-correlating virtual space (vcor), without (NoCP) and with (CP) counterpoise correction. $\Delta E^{(n)}$ is the $n$-body contribution, the difference between the cumulative $n$-body and $(n-1)$-body interaction energies, so that $E_{int} = \Delta E^{(2)} + \Delta E^{(3)} + \Delta E^{(4)}$ (the monomer geometries are those of the tetramer, so there is no 1-body term). For CP all subsystems are computed in the basis of the full tetramer. For the augmented bases the vcor virtual space includes the diffuse (Level 1) correlating shells in addition to the valence-correlating (Level 0) shells (vcor); the columns vcor-L0 give the Level 0 shells only, consistently in the supermolecular and all counterpoise calculations (for the bases without diffuse functions vcor is Level 0 and no separate column entry is given). All values in kJ/mol.}
\resizebox{\textwidth}{!}{%
\begin{tabular}{llrrrrrrrr}
\toprule
 & & \multicolumn{4}{c}{NoCP} & \multicolumn{4}{c}{CP}\\
\cmidrule(lr){3-6}\cmidrule(lr){7-10}
Basis & & unc & con & vcor & vcor-L0 & unc & con & vcor & vcor-L0\\
\midrule
cc-pVDZ & $\Delta E^{(2)}$ & $-136.40$ & $-129.66$ & $-134.58$ & -- & $-72.01$ & $-65.29$ & $-71.17$ & -- \\
 & $\Delta E^{(3)}$ & $-26.62$ & $-26.61$ & $-26.63$ & -- & $-27.36$ & $-26.27$ & $-27.32$ & -- \\
 & $\Delta E^{(4)}$ & $-4.19$ & $-4.03$ & $-4.13$ & -- & $-1.88$ & $-1.71$ & $-1.85$ & -- \\
\addlinespace[2pt]
 & $E_{int}$ & $-167.20$ & $-160.31$ & $-165.34$ & -- & $-101.26$ & $-93.27$ & $-100.34$ & -- \\
\midrule
aug-cc-pVDZ & $\Delta E^{(2)}$ & $-89.78$ & $-95.19$ & $-95.41$ & $-103.07$ & $-77.02$ & $-74.70$ & $-76.08$ & $-64.30$ \\
 & $\Delta E^{(3)}$ & $-24.26$ & $-22.97$ & $-23.08$ & $-25.18$ & $-24.53$ & $-24.37$ & $-24.53$ & $-26.18$ \\
 & $\Delta E^{(4)}$ & $-2.34$ & $-2.57$ & $-2.55$ & $-3.48$ & $-2.20$ & $-2.18$ & $-2.19$ & $-2.09$ \\
\addlinespace[2pt]
 & $E_{int}$ & $-116.38$ & $-120.74$ & $-121.04$ & $-131.73$ & $-103.74$ & $-101.25$ & $-102.80$ & $-92.56$ \\
\midrule
cc-pVTZ & $\Delta E^{(2)}$ & $-110.19$ & $-111.06$ & $-110.94$ & -- & $-80.11$ & $-79.74$ & $-79.74$ & -- \\
 & $\Delta E^{(3)}$ & $-24.02$ & $-23.94$ & $-23.94$ & -- & $-25.99$ & $-26.01$ & $-26.01$ & -- \\
 & $\Delta E^{(4)}$ & $-3.27$ & $-3.28$ & $-3.27$ & -- & $-2.19$ & $-2.19$ & $-2.19$ & -- \\
\addlinespace[2pt]
 & $E_{int}$ & $-137.48$ & $-138.28$ & $-138.14$ & -- & $-108.29$ & $-107.93$ & $-107.93$ & -- \\
\midrule
aug-cc-pVTZ & $\Delta E^{(2)}$ & $-92.90$ & $-95.49$ & $-95.73$ & $-99.85$ & $-85.69$ & $-85.57$ & $-85.67$ & $-78.33$ \\
 & $\Delta E^{(3)}$ & $-24.30$ & $-24.03$ & $-23.94$ & $-24.12$ & $-24.54$ & $-24.55$ & $-24.55$ & $-25.55$ \\
 & $\Delta E^{(4)}$ & $-2.22$ & $-2.22$ & $-2.24$ & $-2.94$ & $-2.22$ & $-2.21$ & $-2.22$ & $-2.22$ \\
\addlinespace[2pt]
 & $E_{int}$ & $-119.42$ & $-121.74$ & $-121.90$ & $-126.91$ & $-112.44$ & $-112.34$ & $-112.43$ & $-106.10$ \\
\bottomrule
\end{tabular}%
}
\end{table*}

\clearpage

%######## TABLE S3 #####
\begin{table*}[t]
\centering
\footnotesize
\caption{\label{tab::rel_nrbasis} Relativistic (Dirac--Coulomb, rel) and nonrelativistic (NR) CCSD(T) calculations with the Dunning basis sets cc-pV$X$Z. First columns: difference of the equilibrium bond length $R_e$ (pm) and harmonic frequency $\omega_e$ (cm$^{-1}$) between the relativistic and the nonrelativistic calculation with the same decontracted (unc) basis set. Further columns: errors of the valence-correlation projection (vcor), relative to the respective unc calculation: total electronic energy $\Delta E$ (m$E_h$), $\Delta R_e$ (pm) and $\Delta\omega_e$ (cm$^{-1}$; dominant isotopologues, second derivative at the minimum of a polynomial fit; rel: sixth degree through 11 points, 0.02~\AA\ spacing). Last three columns: the same errors (rel, vcor) for the comparable Dyall basis sets (DZ and TZ with correlating-function level 0 for cc-pVDZ, cc-pVTZ; Dyall basis sets are not available for H$_2$ in these calculations: --). The NR values are those of Table~1 of the main text.}
\begin{tabular}{llrrrrrrrrrrr}
\toprule
 & & \multicolumn{2}{c}{rel$-$NR (unc)} & \multicolumn{2}{c}{$\Delta E$(vcor)} & \multicolumn{2}{c}{$\Delta R_e$(vcor)} & \multicolumn{2}{c}{$\Delta\omega_e$(vcor)} & \multicolumn{3}{c}{rel, Dyall (vcor)}\\
\cmidrule(lr){3-4}\cmidrule(lr){5-6}\cmidrule(lr){7-8}\cmidrule(lr){9-10}\cmidrule(lr){11-13}
Molecule & Basis & $\Delta R_e$ & $\Delta\omega_e$ & rel & NR & rel & NR & rel & NR & $\Delta E$ & $\Delta R_e$ & $\Delta\omega_e$\\
\midrule
H$_2$ & cc-pVDZ   & 0.00 & 0.0 & 1.00 & 1.00 & 0.30 & 0.31 & $-7.4$ & $-8.9$ & -- & -- & -- \\
\midrule
CO   & cc-pVDZ   & $-0.01$ & $-1.0$ & 21.87 & 21.80 & 0.18 & 0.19 & 0.1 & $-0.3$ & 42.21 & 0.12 & 5.2 \\
     & cc-pVTZ   & $-0.02$ & $-1.0$ & 5.98 & 5.94 & 0.03 & 0.03 & $-1.0$ & $-1.0$ & 17.59 & 0.04 & $-1.7$ \\
\midrule
CS   & cc-pVDZ   & $-0.04$ & $-1.3$ & 11.59 & 11.29 & 0.24 & 0.24 & $-3.2$ & $-3.1$ & 16.50 & 0.34 & $-3.2$ \\
\midrule
CSe  & cc-pVDZ   & $-0.39$ & $-2.1$ & 14.56 & 13.98 & 0.44 & 0.44 & $-5.7$ & $-5.6$ & 19.42 & 0.54 & $-5.0$ \\
\bottomrule
\end{tabular}
\end{table*}

\end{document}